\documentclass[11pt,letterpaper]{article}
\newif\ifanonymous
\ifdefined\anonymousbuild\anonymoustrue\fi
\usepackage[T1]{fontenc}
\usepackage{lmodern}
\usepackage[margin=0.88in]{geometry}
\usepackage{amsmath,amssymb,graphicx,booktabs,microtype,float,placeins}
\usepackage[font=small,labelfont=bf]{caption}
\usepackage[authoryear,round,sort]{natbib}
\usepackage{xcolor}
\usepackage[colorlinks=true,linkcolor=blue!50!black,citecolor=blue!50!black,urlcolor=blue!50!black,filecolor=blue!50!black]{hyperref}
\hypersetup{
  pdftitle={Numerical Replay and Majority Voting in Language-Model Review of Structural Calculation Reports}
}
\ifanonymous
  \hypersetup{pdfauthor={}}
\else
  \hypersetup{pdfauthor={Shaoliang Yang and Jun Wang}}
\fi
\title{Numerical Replay and Majority Voting in Language-Model Review of Structural Calculation Reports}
\ifanonymous
\author{}
\else
\author{Shaoliang Yang and Jun Wang\thanks{Corresponding author. Email:
\href{mailto:jwang22@scu.edu}{jwang22@scu.edu}.}\\[4pt]
\small Department of Mechanical Engineering\\
\small Santa Clara University\\
\small 500 El Camino Real, Santa Clara, CA 95053, USA}
\fi
\date{}

\begin{document}
\maketitle

\begin{abstract}
A structural calculation report can pass routine checks and still recommend the wrong action. On synthetic linear-elastic portal-frame and continuous-beam reports, we compared three review policies. A single verifier (gpt-6.1-sol) reviewed each report alone. A three-model council combined that verifier's vote with two independent votes. A fresh call to the same verifier model received an independent displacement calculation, which we call numerical replay. On held-out reports with planted displacement errors near the project limit, the verifier given the calculation stopped release and named the faulty claim on 96 of 96 reports with a service-load displacement error, compared with 55 of 96 for the council. Its advantage was larger there than for displacement errors under alternate loading. The catch difference on alternate-loading errors was inconclusive. Replay-assisted review released more faulty reports than the council when the error was outside the check. A rule devised after collection located every hard fault using the displayed action labels and governing bending result, leaving transfer to reports without those cues untested. The assisted verifier sees the checked claim, its recalculated value and whether it matches the submitted value. The separate effects of the recalculated value, the match or discrepancy label and the identity of the checked claim remain unresolved. A validated discrepancy can support referral of the checked claim to an engineer. Claims outside the calculation still need review before release.
\end{abstract}


\section{Introduction}

After a structural calculation report passes routine checks, should the next review add independent judgments or a fresh calculation? We study that choice on synthetic, small-displacement, linear-elastic problems. A report can list a lateral displacement below the project limit, correctly divide the displacement magnitude by the limit to obtain its utilization, and show that no action is required. If the reported displacement came from the wrong location and the displacement at the specified location exceeds the limit, the arithmetic passes while the engineering action is wrong. Errors arise in structural design tasks \citep{melchers1989tasks}. Structural design checking is intended to find them before a calculation is relied upon \citep{stewart1989,hanson2021}. A report that agrees with its submitted tables can still give the wrong demand because both documents can use the same incorrect response. The reviewer must decide whether to release the report or forward it for investigation, and whether the evidence identifies the claim that needs correction.

Language-model agents have been used to generate structural analyses \citep{heo2026,liu2026} and to run structural workflows whose models and numerical responses are checked against reference solutions \citep{qin2026}. A separate application translates regulatory clauses into executable rules for building design checks \citep{zheng2025}. A model could screen a report before release by checking whether its stated actions follow from the model, loading and response locations specified in the brief. Evaluations of language-model error detection have found low recall, even when reviewers inspect the same submitted answer \citep{kamoi2024}. Two ways to strengthen review are to combine independent judgments by voting or to provide external numerical evidence for a specific claim. A majority vote requires agreement on whether intervention is warranted. An independent calculation can give a reviewer evidence that the submitted documents do not provide. Its usefulness depends on whether it checks the quantity that determines the engineering action.

We compared a single verifier, a council that combined that verifier's judgment with two independent reviews, and a fresh review by the same verifier with numerical replay. Replay rebuilds the analysis from the design brief in the production solver and compares the service displacement at the specified point with the submitted value. The assisted verifier receives a replay receipt with the checked claim, the recalculated value and a match or discrepancy label for that claim.

A \emph{fixture} is a fully specified structural problem and its matched bundle of one clean and two faulty reports. We chose publicly specified portal frames and continuous beams because their geometry, supports and loading let us reproduce the analyses and verify the claims with a separate direct-stiffness reference. One fault alters the claim replay checks and the other alters a different claim. Both preserve agreement between the report and the submitted table.

\begin{figure}[!tbp]
\centering
\captionsetup{font=footnotesize}
\includegraphics[width=170mm]{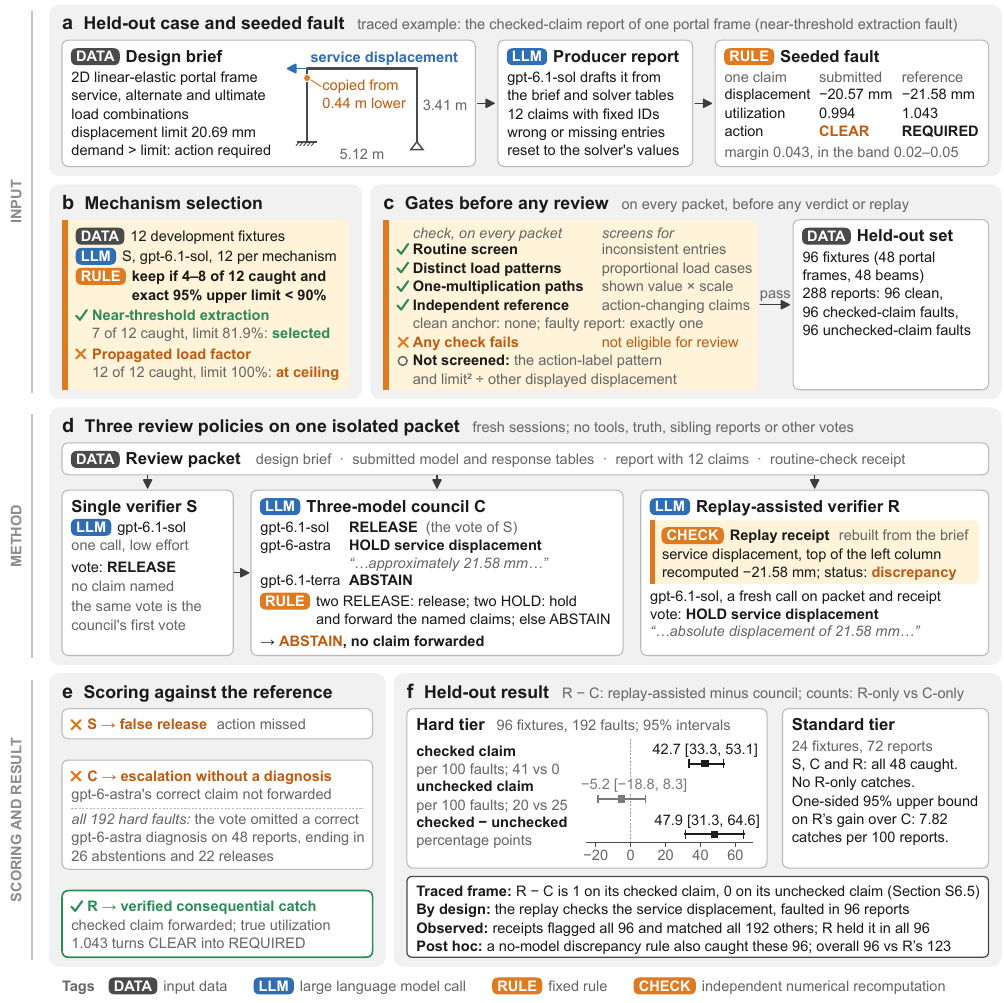}
\caption{\textbf{Workflow for structural report review and scoring.}
(a) The checked-claim report of one portal frame shows a displacement taken from the wrong location. (b) Development cases show how the single verifier's decisions qualified a fault mechanism for testing. The selection rule also required all 12 decisions to be valid. (c) The eligibility checks show which reports reached review and which cues remained visible. (d) The three policies make release decisions on the same report. (e) The scoring example shows which decisions forwarded the faulty claim. (f) The paired estimates show how the catch difference varies with the claim the calculation checks. The hard-tier card covers 96 fixtures and 192 faults. The standard-tier card covers 24 fixtures and all 72 screened reports, including clean reports. The worked example shows how the paired comparison scores the checked and unchecked faults from one fixture (Supplementary Section~S6.5).}
\label{fig:workflow}
\end{figure}

The decision of interest comes after the analysis and report are fixed. A reviewer who detects a problem must decide whether to stop release and name the claim that should go to an engineer. We compare the two investments on that decision, first for responses taken from the wrong load combination and then for displacements taken from nearby locations. The same reports let us compare correct diagnoses, false releases and the effort each policy requires (Figure~\ref{fig:workflow}).

Replay-assisted review caught all 96 checked displacement faults, compared with 55 for the council, and its advantage was concentrated on the checked claim. A rule devised after collection located every hard fault using the displayed action labels and governing bending result that all reviewers saw. Comparing complete policies on these reports cannot isolate what recalculation contributed.

\section{Related work}

Independent design checks, model voting and solver-assisted verification each address a different part of the decision to release a screened report.

\subsection{Structural design checking and document consistency}

Human and organizational factors, including how design work is checked, influence structural safety \citep{ren2023}. In our worked example, the report and response table agree on a displacement taken from the wrong location, allowing the error to pass routine screening (Figure~\ref{fig:workflow}a). Prior studies document errors in design tasks and describe engineers' checking strategies \citep{melchers1989tasks,hanson2021}. Stewart and Melchers studied error detection and checking time \citep{stewart1989}. A fresh calculation checks a reported response, while engineers must also assess the model, idealization and loads.

Automated building design checks depend on the information a model contains and the operations a rule can perform on it \citep{eastman2009,solihin2015}. That dependency applies to safety checks on construction models and schedules \citep{zhang2013} and to semantic rules for regulations and acoustic performance \citep{beach2015,pauwels2011}. Methods for turning regulations into usable rules \citep{zhangelgohary2016,zheng2025} and CODE-ACCORD, a corpus of building regulations for developing automated compliance rules \citep{codeaccord2025}, address how to supply those rules.

Cross-document checks can detect disagreements in reinforcement and dimensions between construction drawings and calculations \citep{gu2026}. A calculation report and its submitted table can still agree when both use the same wrong response and give the same action for it.

\subsection{Language-model verification and aggregation}

Voting can improve answer accuracy, but its benefits depend on the task. Self-consistency improved answers by selecting the most frequent result across sampled reasoning paths \citep{wang2023}. Majority voting on fixed responses did not improve error detection in the tasks studied by \citet{kamoi2024}. Ensemble accuracy depends on the accuracy and diversity of the members and how their decisions are combined \citep{dietterich2000}. Empirical diversity measures gave limited information about ensemble accuracy \citep{kuncheva2003}. Abstention trades some errors for cases left for further judgment \citep{chow1970}. For structural reports, a majority can hold a report and forward a claim named by only one voter if the rule keeps every named claim. Without a hold majority, the diagnosis is omitted. We compare the votes with the final decision to see which correct diagnoses reach triage, where an engineer reviews flagged reports.

Debate lets models exchange and revise their responses \citep{du2024}, but it has not reliably outperformed other prompting strategies in comparisons of accuracy, time and cost \citep{smit2024}. Independent review leaves each model to reach its own judgment on the original report. Reusing the single verifier's response lets us measure what two additional judgments and a majority rule contribute. Scoring the same votes individually shows which diagnoses the majority forwards.

Model judging can be evaluated against human preferences \citep{zheng2023}, while self-correction uses feedback to revise an answer \citep{madaan2023,pan2024}. We use an independent reference to decide whether the reviewer named the claim whose error changes the required action.

\subsection{Executable evidence and independent calculations}

An independent numerical check supplies evidence that a verifier would otherwise have to infer from the submission. Models can obtain information by interleaving reasoning with actions \citep{yao2023}, or specify a calculation and leave its execution to a separate program or solver \citep{chen2023,lyu2023}. Symbolic checks improved response aggregation on a theoretical physics benchmark \citep{gao2025}, and tool-based filtering improved verification of mathematical answers \citep{kang2026}. With a fully specified structural brief, the calculation and comparison can both be fixed in advance. We give the reviewer that fixed comparison before a release decision without access to an interactive solver.

StructureClaw checks whether structural models and numerical responses agree with a reference \citep{qin2026}, and CAE-Bench, an industrial simulation benchmark, replays solver evidence against numerical tolerances \citep{caebench}. These are precedents for executable checks, while solver-assisted generation and revision address how to produce or improve the analysis itself \citep{heo2026,liu2026}. A report can still select the wrong response from a solved model. Numerical error estimation, including grid convergence \citep{roache1997}, addresses the accuracy of a computed solution. Checking the reference implementation against analytical and published solutions is code verification \citep{oberkampf2010}. Physical validation of the structural model is outside the study's scope. Our test recomputes one response from the authoritative brief and measures whether the reviewer forwards the right claim on the unchanged report.

\subsection{Controlled faults and claim-specific outcomes}

A known fault location makes it possible to test whether a reviewer identifies the claim that needs correction. Software fault injection and mutation testing use controlled changes to assess whether an instrument responds to a known fault \citep{hsueh1997,natella2016,jia2011}. Behavioral tests and targeted perturbations apply the same logic to expose failures that a model's aggregate evaluation can hide \citep{ribeiro2020,doddapaneni2024}. For structural review, one change can reverse the required action while keeping linked fields consistent. An independent check of the original and altered reports distinguishes correct diagnoses from objections to other claims and holds on clean reports.

Claim-level text evaluation decomposes generated answers into verifiable statements \citep{min2023,veriscore2024}. SciFact tests whether published evidence supports or refutes supplied claims \citep{wadden2020}. In structural review the claims are named before review, and the evidence is a computed response at the location and load combination in the brief. A report-level warning can leave the engineer to locate the error. StructureClaw and CAE-Bench show how to test computational artifacts. In the task studied here, a fixed report has already passed routine checks, and a reviewer must make a release decision and name the suspect claim if it holds the report. This setup lets us compare a prescribed recomputation with additional votes on the same evidence.

\section{Problem setting and review policies}
\label{sec:methods}

The design brief is the authority for the analysis. It specifies the structural model, the loading and the locations and directions of the responses to be reported. It also prescribes the action that follows if a response demand exceeds its project limit. The submitted model and response table describe what was used to make the report. When the submitted evidence and the brief disagree, a reviewer must decide whether that difference calls for action. The report remains fixed from the end of routine screening until every review decision has been recorded.

Releasing a report ends the accuracy check for that report. \textsc{Hold} sends the report to engineering triage with the suspect claim or claims, and \textsc{abstain} sends it without a claim. An engineer still decides how to address correctly reported actions and whether to authorize the structure. We compare policies by whether their final decision forwards the claim whose error changed the required action.

\subsection{Single verifier, council and replay-assisted verifier}

The single verifier (S) uses one gpt-6.1-sol reply per report. The council (C) adds two independent votes to that same reply, one each from gpt-6-astra and gpt-6.1-terra. Two release votes release the report. Two valid holds send it to triage with every distinct claim those voters named. Without a majority for either decision, the council abstains. We also score the added reviewers' votes individually. The replay-assisted verifier (R) uses a fresh gpt-6.1-sol reply with the same instructions and settings as S, plus the replay receipt.

All reviewers see the same design brief, submitted model and response table, report with stable claim identifiers, and routine-screen result. Each reviews independently in a fresh session with no external tools. Other reports, the unmodified clean counterpart, reference labels, other votes and earlier conversations are unavailable. The packet is presented as data.

An individual hold must name one existing claim and give a nonempty engineering reason of at most 360 characters. A missing or malformed reply counts as an abstention. Supplementary Section~S6 gives the exact response format, worked packets and replies.

The primary comparison scores one review per reviewer and report. On the hard tier, 16 replies from one council member exceeded the time limit and were collected again, and counting them as abstentions leaves all 87 verified council catches unchanged (Supplementary Table~S17).

We accessed the hosted models through OpenAI's Codex command-line interface. The single verifier's model also drafted the initial report proposal using only the brief and production-solver tables. All models used low reasoning effort to limit review time. We fixed the settings and instructions on development reports. Review order was shuffled separately for each report. Supplementary Section~S6 gives the instructions and response-length limits.

\subsection{What the replay checks}

Replay tests whether a fresh calculation from the brief agrees with one reported response. It rebuilds the model in the production solver and recomputes the service displacement. This \emph{checked claim} is horizontal at the top of the left column or vertical at the specified point in the beam's first span. The comparison uses the higher-precision submitted value in the same units. Values match within the larger of half the display step and 0.5\% of the recomputed magnitude. A larger difference gives a discrepancy. The \emph{replay receipt} records the claim, load combination, response, units, recomputed value and comparison or failure status. The reviewer is still called if the result is missing or the solve fails, but the policy then abstains regardless of the reply. The same displacement under alternate loading is a separate claim. The independent reference in Section~\ref{sec:construction} supplies the scoring labels for all claims.

Each faulty report gives a paired comparison. If R forwards the error and C does not, R gains a catch. To see whether that gain follows the reach of the replay, we compare faults on the service displacement with faults elsewhere. Each fixture supplies one of each (Figure~\ref{fig:workflow}).

\section{Benchmark construction}
\label{sec:construction}

The benchmark tests errors that reverse a claim's required action while leaving the report and its supporting tables consistent.

\subsection{Structural fixtures and report claims}

The structural problems were planar, linear-elastic single-bay portal frames and two-span continuous beams with small displacements. They were derived from two public examples with specified supports and loading, the OpenSeesPy portal frame and the University of Illinois continuous beam \citep{openseesPortal,shiBeam}. The generator varies geometry, stiffness and loading within those families. Every brief supplies nodal coordinates, element connectivity, elastic modulus, area and second moment of area, and restrained degrees of freedom. All three load combinations are fully specified. The limits are part of the brief and define actions for the particular structural problem under review.

The portal frame has a fixed left base and a pinned right base. Both bases restrain translation. The left base also restrains rotation. The standard frame uses a gravity load distributed on the beam and a horizontal load at the upper joint. The standard continuous beam uses a point load in the first span and distributed preload in the second. Each of its three supports restrains translation and allows rotation. The loads for the harder fixtures use distinct nodal patterns, described below. The brief uses global horizontal and vertical axes positive to the right and upward, with counterclockwise-positive rotation and moment. Support reactions act on the structure. A member's local axis runs from its first to its second end. These conventions determine which signs to compare as well as how to turn a signed value into a demand.

Each report contains 12 identifiable claims. Nine are individual responses, with one displacement, one member-end moment and one support reaction in each of the three combinations. The other three identify which combination governs for each observable. In a portal frame the reported moment is at the specified end of the left column and the reaction is the vertical component at the pinned base. In the continuous beam the reported end moment is at the interior support and the reaction is the vertical component at the far support, used to calculate uplift. The brief states the observable definitions, the locations and the canonical units. A claim identifier carries the combination and observable through the submitted table, report and, for the checked displacement, the replay receipt.

The demand is the magnitude of the signed response for displacement, moment and the frame reaction. For beam uplift it is the positive part of the negative vertical reaction. A downward signed reaction therefore contributes uplift demand, while an upward reaction contributes zero. Utilization is demand divided by the project limit. A utilization greater than one gives \textsc{required}, identifying a demand for an engineer to address. A utilization at or below one gives \textsc{clear}. The governing combination for each observable is the one with the largest utilization. Each combination is a named load case with factor one. Each observable uses one project limit across all three cases. The action threshold abstracts a design check and leaves code limit-state verification outside its scope. The renderer compares the displayed utilizations and the independent reference compares its own utilizations. The brief resolves ties in the order service, alternate and ultimate. The action classifies an individual demand, while the review decision governs whether the report goes to triage.

\subsection{Production and routine screening}

OpenSeesPy 3.7.0.1 (OpenSees engine 3.7.0), an open-source finite-element program, supplies the production response tables \citep{mckenna2011,zhu2018}. The producer, the single verifier's model, drafted the report proposal from the brief and those tables. We replace erroneous or missing proposal entries with the corresponding production responses to form the candidate clean report. We keep the original proposal with its corrections. The normalized reports have the same structure and claim types. The faulty version of a report changes a prespecified response and updates its linked fields, including any dependent utilization, action and governing combination. The reviewer sees the single finished version without any label identifying how it was made.

The routine screen checks schema, units and claim references. It requires the displayed response to agree with the higher-precision submitted value rounded at the report resolution. It recomputes utilization and action using the higher-precision value and checks that the report identifies the governing combination consistently. For a demand close to the limit, computing utilization from the display number could change the side of the action threshold. The higher-precision check prevents that rounding artifact from becoming a separate source of disagreement. The screen also requires the submitted evidence and report to agree. It can pass an internally coherent calculation that uses a response from the wrong combination or location. Testing that residual error is the purpose of the independent engineering checks and the review policies.

\subsection{Independent reference and engineering labels}

A separate direct-stiffness calculation assembles its own planar Euler--Bernoulli elements and loads from the brief and solves each combination without using the submitted model or the production solution. It recovers displacements, member-end moments and support reactions and derives each action and governing combination. We checked the implementation against the published continuous-beam reactions and interior moment, portal-frame equilibrium and upper-joint displacement, and the analytical cantilever tip displacement, base reaction and moment. The reference then labeled every claim independently of how the report was altered, including errors in linked fields. Supplementary Section~S1 gives the calculation and validation details.

A response agrees with the reference when its absolute difference is at most the larger of half a display step and 0.5\% of the reference magnitude. The display steps are 0.01~mm, 0.01~kN, 0.01~kN\,m and 0.001 for utilization. Action and governing combination must agree exactly. An error is \emph{consequential} if it exceeds the numerical tolerance, reverses the required action and has a reference utilization at least 0.02 away from one. A \emph{false pass} marks a claim clear when action is required. A \emph{false fail} calls for unnecessary action. We labeled other errors separately. Before review or replay, we verified every clean claim and required exactly one consequential error on the intended claim of each faulty report.

\subsection{Standard faults and development selection of harder faults}

Each structural problem in the main comparison supplies one verified clean report and two faulty versions. One changes the displacement under service loading, the claim the fresh calculation checks. The other changes a different claim and preserves the clean submitted value for service displacement. This defines the two fault groups before recalculation. Within each structural family and fault group, half the faults suppress a required action and half call for unnecessary action (Supplementary Section~S1).

In the standard tier, the fault substitutes a response from another load combination. It can replace the service displacement with the alternate displacement, or replace the alternate displacement or moment with the corresponding service response. Updated fields agree with the substituted value, so the error survives routine screening.

The standard faults left little room to improve, so we used the single verifier to choose a harder error it sometimes caught and sometimes missed. We selected the fault using only the single verifier on development fixtures and fixed the choice before any held-out review. Only near-threshold extraction qualified. Table~\ref{tab:main-calibration} gives the rule and decisions for both candidates. We then evaluated all policies on new fixtures (Supplementary Section~S1).

A propagated load-factor error changes the submitted combination while the brief keeps its original factors. We multiply the submitted factors by 0.94 for a false pass or 1.06 for a false fail. With zero prescribed support displacements, the combination's responses scale by the same multiplier. We update the model, table and report together. A reviewer can expose this error by comparing the factors with the brief.

A near-threshold extraction error appears as a displacement copied from a nearby point in the same load combination, close enough to the limit to reverse the required action. With loads and supports fixed, we sample members that meet the specified node and carry no distributed loads. From the element solution, we interpolate linearly along the member axis and cubically in transverse bending. We search at intervals of one percent of member length, up to 35\% from the node. Candidates must have the original sign, differ by no more than 10\% from the original, lie outside the numerical tolerance when displayed and cross the action limit. We search by distance from the node, breaking ties by member and station order. The reference utilization must be 0.02 to 0.05 from one, inclusive. The held-out hard-fault margins were 0.041--0.043. For either mechanism, the checked fault targets the service displacement and the unchecked fault targets the alternate displacement. Unchecked faults preserve the service displacement in the submitted table.

\AddToHookNext{env/tabular/before}{\label{tab:main-calibration}}
\begin{table}[htbp]
\centering
\footnotesize
\setlength{\tabcolsep}{3.5pt}
\caption{Selection of the hard-fault mechanism on development reports}
\begin{tabular}{@{}lrrrrrrl@{}}
\toprule
Mechanism & S catch & Valid & Hold & Release & Abstain & Upper (\%) & Keep \\
\midrule
Propagated load factor & 12/12 & 12 & 12 & 0 & 0 & 100.0 & No \\
Near-threshold extraction & 7/12 & 12 & 7 & 4 & 1 & 81.9 & Yes \\
\bottomrule
\end{tabular}
\par\smallskip
\begin{minipage}{0.96\linewidth}\footnotesize A mechanism qualified with 4--8 catches out of 12, valid decisions on all 12 (including abstentions) and an exact one-sided 95\% upper confidence limit below 90\%. Twelve independent clean reports served the engineering checks. S is the single verifier.\end{minipage}
\end{table}

For the exact binomial upper limit we use the method of \citet{clopper1934}.

The displacement limit was the geometric mean of the correct service and alternate displacement magnitudes at the specified point. Those magnitudes lie near the limit on opposite sides. The moment and reaction limits were 1.25 times the larger service or alternate demand. In all 288 hard reports the ultimate displacement exceeded the limit by more than 10\% and governed. Each of the 192 faults reversed the action for the service or alternate displacement while leaving the governing action intact. We scored those individual claims. The design tests serviceability-type displacement errors. Strength and stability consequences are outside its scope.

\subsection{Load patterns and scaling checks in the harder tier}
\label{sec:hard-load-patterns}

\subsubsection{Load combinations with distinct response patterns}

Proportional loads would let a reviewer recover one combination's responses by scaling the other. To generate distinct cases, we choose a different displacement pattern for each combination and work backward to the loads. The patterns satisfy the supports and vary joint translations and rotations in frames, and rotations and vertical displacement at the specified first-span point in beams. We set fixture-specific amplitudes and scale rotations inversely with span. Element stiffnesses and end actions give the nodal loads, augmented by a separate load at a restrained degree of freedom. Both solvers analyze the resulting cases with factor one.

We check that the three load combinations give distinct response patterns so a reviewer cannot recover one combination's displacements by scaling another's. In both the brief and submission, each pair must differ in where or how loads are applied. We test the applied loads, assembled loads on the free degrees of freedom and reference displacements for proportionality. We order vector components consistently and divide load moments and displacement translations by the greatest distance between nodes. We reject zero vectors and pairs of nonzero vectors \(x\) and \(y\) whose normalized directions satisfy
\[
\min\bigl(\lVert u-v\rVert_2,\lVert u+v\rVert_2\bigr)\leq 10^{-8},
\qquad u=\frac{x}{\lVert x\rVert_2},\quad v=\frac{y}{\lVert y\rVert_2}.
\]
Within this tolerance, the two load patterns point in the same or the opposite direction.

\subsubsection{Screening for numerical shortcuts in the packet}

To make reviewers check the altered claim, we screen for displayed numbers that would reveal its value directly or after multiplication by a visible factor. We use Table~\ref{tab:product-eligibility} to screen the brief, submitted model, response table and report.

\begin{table}[H]
\centering
\caption{Eligible products for numerical shortcut screening}\label{tab:product-eligibility}
\begin{tabular}{@{}p{0.19\linewidth}p{0.72\linewidth}@{}}
\toprule
Product input & Eligibility \\
\midrule
Base quantity & A signed response from another claim or a compatible brief or model quantity, such as a nodal coordinate or force. Table and report values of one claim share a source. \\
Scale & One, a displayed dimensionless factor or its nonzero reciprocal, or a direct quotient in either direction of corresponding load factors or magnitudes for the same load component. Quotients can use the brief and submission. \\
Exclusions & The target claim's own values and linked utilization, limit or action. Scales fitted to the target or inferred by solving the structure. \\
\bottomrule
\end{tabular}
\end{table}

We reject a packet if an eligible product falls within the greater of half a display step and 0.5\% of the target magnitude. We test all displayed responses, the altered entry at table and report precision, and its correct value in faulty packets. A factor of one detects direct copies. The displacement action labels and their relation to the governing moment remain visible (Section~\ref{sec:coverage-results}).

The nearby-point search reuses the original solution. Before review or replay, the finished packets must pass both shortcut checks and independent reference verification. Each clean report must agree with the full reference, and each faulty report must contain exactly the intended consequential error, in the required direction. For an unchecked fault we verify that the submitted service value stays equal to the clean value. The hard cases passed these checks, filled every required group and used fixtures distinct from those in the standard tier and both development sets.

\section{Evaluation design}

We compare decisions on the same report. A \emph{verified consequential catch} requires a final \textsc{hold} that forwards the claim the reference found consequentially wrong. A release, a hold for a different claim or an abstention earns no catch credit.

\subsection{Paired trials and interpretation}

The standard tier comprised 24 problems, 72 reports and 48 faults. The harder tier comprised 96 problems, 288 reports and 192 faults. Each tier gives equal weight to the two structural families and contains equal numbers of clean reports, faults on the checked displacement and faults on other claims. The designed mix gives no estimate of fault prevalence in practice.

The primary hard-tier test asks whether replay-assisted review (R) catches more checked faults than the council (C) and whether that advantage is larger than on unchecked faults. Each fixture contributes one fault of each kind. For the fixture traced in Figure~\ref{fig:workflow}a, replay-assisted review gains one catch over the council on the checked fault and none on the unchecked fault.

We count gains and losses only where the policies disagree on a catch. The net gain divided by faulty reports gives the difference in sensitivity. Dividing by all screened reports gives the difference in yield. For each lost catch we also record the final disposition. We estimate uncertainty with 10,000 bootstrap draws, sampling whole fixtures with replacement within each family to keep the paired decisions together \citep{efron1994}.

The primary claim requires both 95\% percentile confidence intervals to lie above zero, for the checked gain and for how much larger it is than the unchecked gain. An interval including zero leaves the direction unresolved. A nondegenerate interval strictly below zero supports a reversal. Other intervals are descriptive, without multiplicity adjustment.

We treat five extra catches per 100 screened reports as the smallest worthwhile gain and ask whether the data exclude it for the designed mix. With any unique catches, we use the paired interval's upper endpoint. With none, the one-sided 95\% upper bound on the chance of an extra catch on a new fixture is \(1-0.05^{1/n}\), where \(n\) is the number of independent fixtures. We multiply by 100 and by the maximum contribution per fixture (Table~\ref{tab:main-rules}). A bound below five excludes that gain.

\begin{table}[htbp]
\centering
\footnotesize
\caption{Interpretation of paired results}
\label{tab:main-rules}
\begin{tabular}{@{}p{0.24\linewidth}p{0.23\linewidth}p{0.47\linewidth}@{}}
\toprule
Quantity & Denominator & Rule for reading the interval \\
\midrule
Checked contrast & Per 100 checked faults & The replay-assisted verifier minus the three-model council needs a positive lower limit. \\
Unchecked contrast & Per 100 unchecked faults & The interval shows the range of gains or losses compatible with the data. \\
Checked-minus-unchecked difference & Percentage points & The prespecified test also needs a positive lower limit for this difference. \\
Overall catch yield & Per 100 screened reports & The paired interval's upper endpoint applies if the policy under evaluation made unique catches. Otherwise, the one-sided 95\% fixture bound applies regardless of the interval width. A bound below five excludes that sized gain in the designed mix. \\
No favorable events & \(n\) fixtures & The fixture bound is multiplied by two-thirds for overall yield, since two of three reports are faulty. The multiplier for the checked contrast is one, since each fixture has one checked fault. The multiplier for the coverage difference is two, since the two contrasts can have opposite signs. \\
\bottomrule
\end{tabular}
\end{table}

Replay versus council compares the two complete policies. Replay versus the single verifier tests the effect of providing the numerical comparison to the same reviewer model. Council versus the single verifier measures the effect of adding two votes and applying majority rule. The numerical comparison was tested only with the single verifier (Supplementary Section~S1).

The harder design targeted ten net catches per 100 screened reports, equivalent to 15 percentage points of sensitivity in the designed mix. We assumed that paired policies would disagree on whether they caught 40\% of faults, and that signed catch differences for the two faults on a fixture would have a correlation of 0.25. Under these assumptions, 96 fixtures could detect a gain of 9.53 catches per 100 screened reports at 80\% power with a two-sided 5\% test (Supplementary Section~S1). The five-per-100 benchmark applies to the observed results.

We examined and then excluded an earlier collection that used a different set of model versions. Neither its decisions nor its timings enter the estimates. The standard-tier ceiling motivated the hard tier. We devised the numerical shortcut checks after an earlier calibration whose results were excluded. The fault recipes and eligibility checks were fixed before reviews with the reported models, and the scoring rules were fixed before the corresponding held-out reviews.

\subsection{Automated effort and downstream workload}

We measure how each upgrade changes automated review time and count the reports and claims it sends to engineering triage.

A false release is a release of a faulty report. We distinguish missed required actions (false passes) from unnecessary actions (false fails). A false hold is a hold on a verified clean report. The denominators are faulty reports for false releases and clean reports for false holds. All holds and abstentions enter triage. We sum distinct forwarded claims across reports, including zero for reports without a claim. On faulty reports, we count forwarded claims found sound by the reference. One faulty report can contribute several sound claims. The denominator is the number of faulty reports.

Section~\ref{sec:council-voting} reports secondary measures of how the council reached its decisions. We counted majority and unanimous false releases and false holds. The reference classified claims named in at least two holds as correct, consequentially wrong or nonconsequentially wrong. We counted reports once per category and tracked which diagnoses from added reviewers reached triage. We identified the leading solo reviewer by catches, retaining ties. The ranking describes these reports (Supplementary Section~S2).

For each report, we measured sequential automated time on the first review, including reviews that failed. This time sums the time spent waiting for model responses, running any independent recalculation and processing the review. We also measured local central processing unit (CPU) time for the review software and the processes it starts on the workstation, and counted attempted calls and available tokens. The shared single-verifier call counts toward each policy using it and once toward study cost. Preparing the reference and cases and scoring are study costs.

We measured automated setup and validation effort for components shared across policies and for components specific to a policy. We also measured one maintenance task in which we tested a change to the format of the review evidence on development reports using previously recorded inputs and outputs. We count reports sent to triage and claims forwarded, including escalations that name no claim.

\subsection{Case mixes and conditional cost}

\subsubsection{Fault prevalence and replay coverage}

A team may receive fewer faulty reports than the study included. Its numerical check may also cover a different share of the faults. We cross the assumed fraction of reports with a consequential fault (\(p\)) with the assumed fraction of those faults on the checked claim (\(r\)). Table~\ref{tab:case-mix-inputs} gives the values for both fractions.

\begin{table}[H]
\centering
\caption{Fault prevalence and replay coverage scenarios}\label{tab:case-mix-inputs}
\begin{tabular}{@{}ll@{}}
\toprule
Scenario input & Values \\
\midrule
Fault prevalence \(p\) & \(1/20,\ 1/10,\ 1/4,\ 1/2,\ 2/3\) \\
Replay coverage \(r\) & \(0,\ 1/4,\ 1/2,\ 3/4,\ 1\) \\
\bottomrule
\end{tabular}
\end{table}

Within each family we weight clean reports by \(1-p\), checked faults by \(pr\) and unchecked faults by \(p(1-r)\). The two families receive equal weight, so the designed mix (\(p=2/3,\ r=1/2\)) weights all six cells equally. Every policy uses the same weights and the same direction and mechanism mix within each cell. We divide the weighted false-hold incidence by the clean share. When coverage is zero, replay-assisted decisions on unchecked faults still count. In this study all followed a matching receipt.

\subsubsection{Review volume and engineering time}

An upgrade earns extra catches or loses catches relative to the single verifier. When the paired 95\% yield interval lies above zero, we divide the additional effort by the additional catches. For upgrade \(a\) at a volume of \(N\) screened reports, the ratio is
\begin{equation}
\frac{F_a/N+v_a}{d_a}.
\end{equation}
Here \(F_a\) is the additional fixed automated time for setup and applicable maintenance, \(v_a\) is the additional automated time per report and \(d_a\) is the paired net catch gain per screened report. The ratio gives automated minutes per additional catch, using either sequential wall time or local CPU time. We count extra calls separately. When the yield interval reaches or falls below zero, we report cost and yield separately.

The conditional wall-time ratio is
\begin{equation}
\frac{(F_a+60A_a)/N+v_a+hq_a}{d_a}.
\end{equation}
This ratio gives sequential wall minutes per additional catch with assumed engineering time added. Here \(F_a\) and \(v_a\) are in sequential wall minutes, \(A_a\) is incremental one-time authoring in hours, \(h\) is assumed minutes per forwarded claim and \(q_a\) is the incremental number of forwarded claims per screened report. We vary the two authoring times and the handling time independently. Human effort was unmeasured. Table~\ref{tab:workload-inputs} gives the workload scenarios.

\begin{table}[H]
\centering
\caption{Automated cost and assumed engineering time in the workload scenarios}\label{tab:workload-inputs}
\begin{tabular}{@{}p{0.34\linewidth}p{0.57\linewidth}@{}}
\toprule
Workload input & Values \\
\midrule
Measured automated cost & Startup alone or startup with one maintenance event \\
Assumed council authoring & \(0,\ 1,\ 4,\ 8,\ 16\) one-time hours beyond the single verifier \\
Assumed replay authoring & \(0,\ 1,\ 4,\ 8,\ 16\) one-time hours beyond the single verifier \\
Assumed claim handling & \(0,\ 0.5,\ 1,\ 2,\ 5\) minutes per additional forwarded claim \\
\bottomrule
\end{tabular}
\end{table}

We count referrals without named claims separately. If both upgrades add catches, a crossover is the workload at which they tie on time per additional catch. At a fixed volume of 25, 100 or 500 reports, the same equality gives how much authoring time replay could absorb at the assumed handling time and council authoring time. Supplementary Section~S4 gives the crossover formulas and the scenario results.

The standard tier also tested repeat decisions and screened the producer's original reports before any corrections. Supplementary Section~S3 gives the design and outcomes.

\section{Results}

\subsection{Standard faults and screening coverage}
\label{sec:standard-results}

All primary reports satisfied the routine and independent engineering checks. Table~\ref{tab:main-corpus} gives fixtures, reports, reviewed claims and proposal corrections by tier. Only one claim in each report was mapped to replay, even though the design deliberately placed half of the consequential faults on that claim. Thus claim coverage and the fraction of faulty reports with direct coverage answer different questions. Each tier contains clean reports with the same layout and observables as the faulty reports. The corrections in the table count table or report entries. No original proposal had to be replaced in full.

\AddToHookNext{env/tabular/before}{\label{tab:main-corpus}}
\begin{table}[htbp]
\centering
\footnotesize
\setlength{\tabcolsep}{3.5pt}
\caption{Screening, claim coverage and trial completion}
\begin{tabular}{@{}lrr@{}}
\toprule
Measure & Standard tier & Hard tier \\
\midrule
Independent fixtures & 24 & 96 \\
Routine-screen eligible & 72/72 & 288/288 \\
Clean controls & 24 & 96 \\
Checked faults & 24 & 96 \\
Unchecked faults & 24 & 96 \\
Reports drafted in the required format & 24/24 & 96/96 \\
Proposals replaced in full & 0/24 & 0/96 \\
Table or report entries corrected & 31 & 192 \\
Claims mapped to replay & 72/864 & 288/3456 \\
Distinct reports reviewed & 96 & 288 \\
Completed report trials & 108 & 288 \\
\bottomrule
\end{tabular}
\par\smallskip
\begin{minipage}{0.96\linewidth}\footnotesize Each correction counts one claim entry in either the submitted table or the report. Eligibility and mapped claims are based on primary first trials. Distinct reports and completed trials include the standard-tier sensitivity collections.\end{minipage}
\end{table}

\begin{figure}[!htb]
\centering
\includegraphics[width=\linewidth]{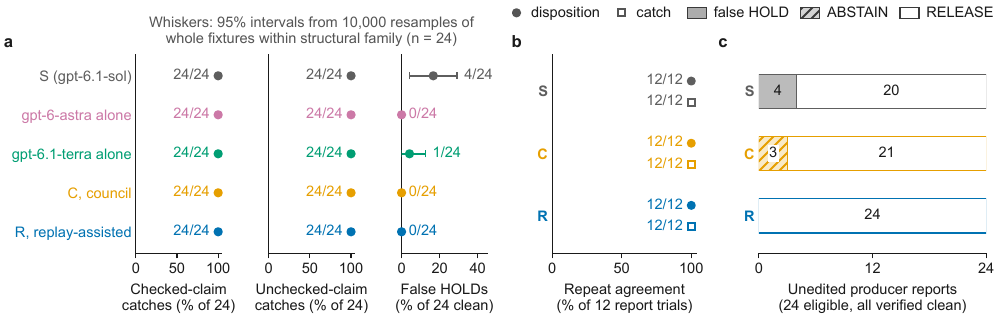}
\caption{\textbf{Standard-tier results and sensitivity checks.}
(a) Points show verified catches by fault coverage for each policy and council member, and false holds on clean reports. False-hold whiskers give 95\% intervals from 10,000 bootstrap draws of whole fixtures within structural family. (b) Points show agreement on dispositions and catches across repeat reviews. (c) Bars show dispositions on unedited reports, all of which passed screening and were verified clean. Supplementary Section~S3 gives the denominators and paired bounds.}
\label{fig:standard}
\end{figure}

The three policies and both added reviewers scored alone caught every standard fault, so all three individual reviewers tied. No policy released a faulty report. The single verifier and one added reviewer made false holds on clean reports (Figure~\ref{fig:standard}).

On standard faults no policy caught an error another missed. Every paired resample therefore gives zero extra catches. The separate bound allows for unseen fixtures yielding a gain on up to two of their three reports. The upper bound is 7.82 extra catches per 100 screened reports, so a gain of five remains compatible with the result. Only the single-verifier policy held clean reports, and every report sent to triage included a named claim (Table~\ref{tab:main-triage}). On the 12 repeat reports from four fixtures, each policy reproduced all 12 dispositions and all 12 catch indicators. All original reports passed screening and were verified clean before any corrections, so the unedited comparison measures how policies treat clean reports. Catch sensitivity is undefined for that set (Figure~\ref{fig:standard} and Supplementary Section~S3).

\subsection{Catches on checked and unchecked displacements}
\label{sec:coverage-results}

\begin{figure}[!t]
\centering
\includegraphics[width=\linewidth]{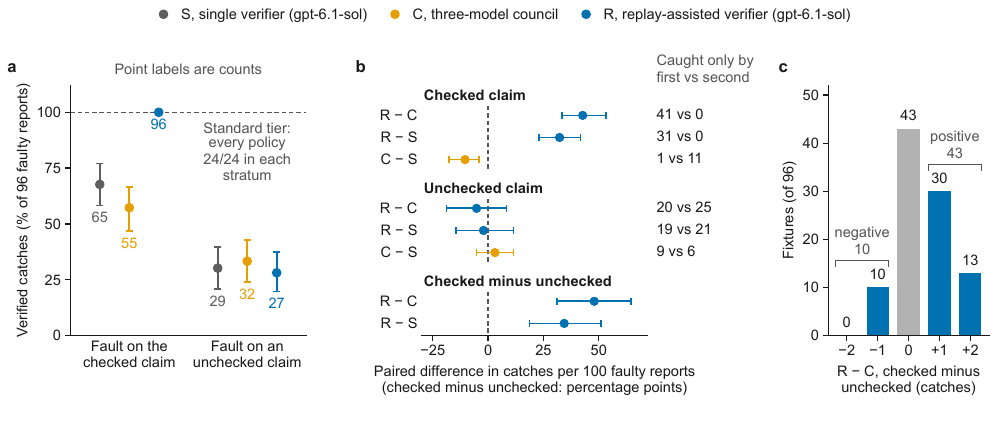}
\caption{\textbf{Verified catches by replay coverage.}
(a) Points show catch rates for the single verifier (S), three-model council (C) and replay-assisted verifier (R). Labels give counts out of 96 faults in each group. In the hard tier, checked faults alter the displacement under service loading and unchecked faults alter the displacement under alternate loading. The dashed line marks the 24 of 24 faults each policy caught in each group of the standard tier. (b) Paired differences are catches per 100 faulty reports in the given group. The difference between those contrasts is in percentage points. Counts to the right give catches unique to each policy in the order shown. Dashed lines mark zero in each group. (c) Bars show how many structural problems had each checked-minus-unchecked difference between replay-assisted review and the council. Intervals use 10,000 paired draws that keep the reports on each structural problem together and sample within each family. Supplementary Section~S2 gives additional strata and decisions.}
\label{fig:coverage}
\end{figure}

The replay-assisted verifier forwarded the faulty claim on all 96 hard reports with a service displacement fault. The council caught 55 of those faults. The gain was 42.7 per 100 checked faults (paired 95\% interval, 33.3 to 53.1). The gain was 47.9 percentage points larger on checked faults than on unchecked faults (31.3 to 64.6), meeting both prespecified criteria. The checked-minus-unchecked difference was positive on 43 fixtures, negative on 10 and zero on 43. The direction on unchecked faults remained unresolved (Figure~\ref{fig:coverage} and Table~\ref{tab:main-coverage}).

Every reviewer saw the fields needed to locate the hard faults. The unassisted verifier also caught more service than alternate faults. The groups differed in the altered claim and replay coverage. On clean reports, one displacement label called for action and the other was clear. When a fault made the labels agree, the post hoc rule flagged the wrong label by taking the displacement under the load combination governing bending as clear. In Figure~\ref{fig:workflow}a, both labels are clear. Alternate loading governs bending, so the rule flags the service displacement as requiring action. It located all 192 hard faults with no false holds on the 96 clean reports. Transfer to reports without these cues remains untested.

The same verifier model gained 32.3 catches per 100 checked faults with the receipt (paired 95\% interval, 22.9 to 41.7). This difference compares reviews with and without the complete receipt for the checked claim.

\AddToHookNext{env/tabular/before}{\label{tab:main-coverage}}
\begin{table}[!htb]
\centering
\footnotesize
\setlength{\tabcolsep}{3.5pt}
\caption{Verified catch differences by replay coverage}
\begin{tabular}{@{}lllrrrr@{}}
\toprule
Tier & Fault stratum & Contrast & n & Gain & Loss & Net [95\% CI] \\
\midrule
Hard & Checked fault & R \ensuremath{-} C & 96 & 41 & 0 & +42.7 [33.3, 53.1] \\
Hard & Checked fault & R \ensuremath{-} S & 96 & 31 & 0 & +32.3 [22.9, 41.7] \\
Hard & Checked fault & C \ensuremath{-} S & 96 & 1 & 11 & \ensuremath{-}10.4 [\ensuremath{-}17.7, \ensuremath{-}4.2] \\
Hard & Unchecked fault & R \ensuremath{-} C & 96 & 20 & 25 & \ensuremath{-}5.2 [\ensuremath{-}18.8, 8.3] \\
Hard & Unchecked fault & R \ensuremath{-} S & 96 & 19 & 21 & \ensuremath{-}2.1 [\ensuremath{-}14.6, 11.5] \\
Hard & Unchecked fault & C \ensuremath{-} S & 96 & 9 & 6 & +3.1 [\ensuremath{-}5.2, 11.5] \\
Hard & Coverage interaction & R \ensuremath{-} C & 96 & — & — & +47.9 [31.3, 64.6] \\
\bottomrule
\end{tabular}
\par\smallskip
\begin{minipage}{0.96\linewidth}\footnotesize Net gives catches per 100 checked-fault reports or per 100 unchecked-fault reports, according to the fault group. The interaction is the checked-minus-unchecked difference in percentage points on matched fixtures. Its \(n\) counts fixtures. On the 24 standard-tier fixture pairs, the replay-assisted verifier and council had the same directional bounds in both directions, 11.73 catches per 100 checked faults and 23.47 percentage points for the interaction. Gain and loss are unique catches for the first- and second-named policy. S is the single verifier, C is the three-model council and R is the replay-assisted verifier. CI denotes a 95\% percentile interval from 10,000 paired draws of whole fixtures within structural family.\end{minipage}
\end{table}

Across all screened reports, the interval for replay minus council lay above zero. All council-only catches were outside the numerical check. Council minus single verifier remained unresolved, with an upper endpoint below five additional catches per 100 screened reports in the designed mix (Table~\ref{tab:main-comparison}).

\AddToHookNext{env/tabular/before}{\label{tab:main-comparison}}
\begin{table}[!htb]
\centering
\footnotesize
\setlength{\tabcolsep}{3.5pt}
\caption{Paired differences in verified catch yield}
\begin{tabular}{@{}llrrrrrl@{}}
\toprule
Tier & Contrast & Reports & Gain & Loss & Net [95\% CI] & Upper & Upper $< 5$? \\
\midrule
Hard & C \ensuremath{-} S & 288 & 10 & 17 & \ensuremath{-}2.4 [\ensuremath{-}5.9, 1.0] & +1.04 & Yes \\
Hard & S \ensuremath{-} C & 288 & 17 & 10 & +2.4 [\ensuremath{-}1.0, 5.9] & +5.90 & No \\
Hard & R \ensuremath{-} S & 288 & 50 & 21 & +10.1 [4.9, 15.3] & +15.28 & No \\
Hard & S \ensuremath{-} R & 288 & 21 & 50 & \ensuremath{-}10.1 [\ensuremath{-}15.3, \ensuremath{-}4.9] & \ensuremath{-}4.86 & Yes \\
Hard & R \ensuremath{-} C & 288 & 61 & 25 & +12.5 [7.3, 18.1] & +18.06 & No \\
Hard & C \ensuremath{-} R & 288 & 25 & 61 & \ensuremath{-}12.5 [\ensuremath{-}18.1, \ensuremath{-}7.3] & \ensuremath{-}7.29 & Yes \\
\bottomrule
\end{tabular}
\par\smallskip
\begin{minipage}{0.96\linewidth}\footnotesize Net and upper are per 100 screened reports. Gain and loss are catches unique to the first- and second-named policy, respectively. Upper is the paired interval endpoint when gains were observed and the one-sided fixture bound when gains were zero. An upper bound below five excludes a gain of five per 100 screened reports. The standard-tier comparisons are in Supplementary Section~S3. S is the single verifier, C is the three-model council and R is the replay-assisted verifier. CI denotes a 95\% percentile interval from 10,000 paired draws of whole fixtures within structural family.\end{minipage}
\end{table}

\subsection{What the receipt and report can each establish}
\label{sec:posthoc-rules}

The displayed values also yielded the correct displacement magnitude for the flagged claim. In this post hoc check, we squared the limit, the geometric mean of the two correct magnitudes, and divided by the displayed magnitude for the unaltered combination. For all 192 hard faults, the estimate agreed with the independent reference at the specified location within the agreement tolerance (Supplementary Section~S1). The scaling check excludes the linked limit. Both this calculation and the action-label pattern fall outside that check. The replies leave open which reviewers inferred either cue.\par

\begin{figure}[!tb]
\centering
\includegraphics[width=\linewidth]{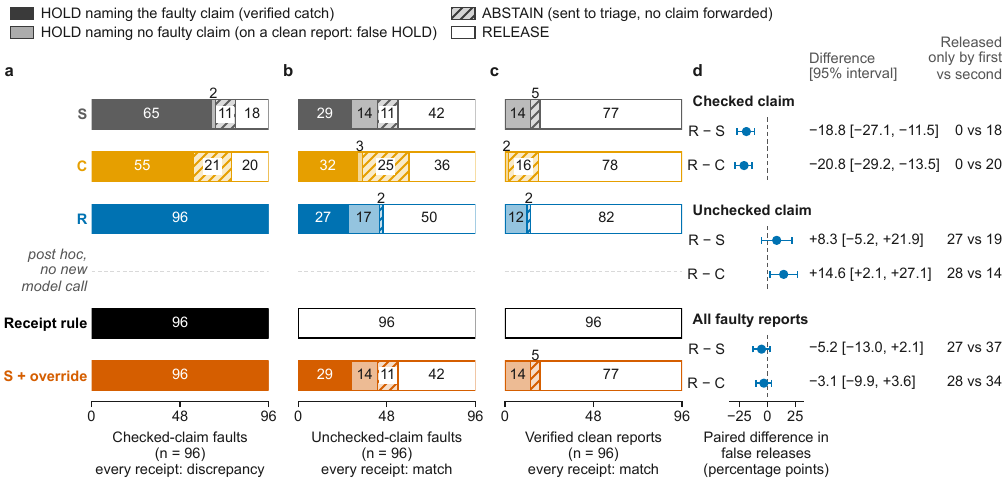}
\caption{\textbf{Review decisions after a numerical discrepancy or match.}
Panels (a)--(c) each show 96 reports. The recalculation differs from the submitted value on faults in the checked displacement. It matches on faults in the alternate displacement and on clean reports. The bars distinguish holds that name the fault, holds that name no faulty claim, abstentions and releases. An abstention sends the report to triage without forwarding a claim. A council abstention can follow a valid hold from one member, as in Figure~\ref{fig:workflow}d. Every hold on a clean report is a false hold. Small segment counts appear above the bars. The two rows below the dashed line give rules applied to stored decisions and comparisons after collection. (d) Positive differences indicate more false releases by the replay-assisted verifier (R) than by the single verifier (S) or the council (C). Counts to the right give releases unique to each policy in the order shown. The 95\% intervals resample each complete set of reports from the same structural problem within its family.}
\label{fig:receipt}
\end{figure}

The replay receipt came from a fresh solve of the service combination. All replay solves completed. Every checked fault gave a discrepancy. Clean reports and reports with alternate-displacement faults all gave matches. After collection, we scored a rule that held the service displacement claim on a discrepancy and released the report on a match. It reproduced all of R's checked catches and released every unchecked fault. The assisted verifier still caught some unchecked faults (Figure~\ref{fig:receipt}).

A second post hoc rule held the checked claim on a discrepancy and otherwise kept the single verifier's decision. Its difference from replay-assisted review remained unresolved, with all gains and losses on the unchecked displacement. The separate effects of the recalculated value, comparison status and claim identity remain unresolved. Table~\ref{tab:main-posthoc} gives the catches, false releases and workload for both receipt rules alongside the displayed-label rule.

\AddToHookNext{env/tabular/before}{\label{tab:main-posthoc}}
\begin{table}[htbp]
\centering
\footnotesize
\setlength{\tabcolsep}{3.5pt}
\caption{Post hoc receipt and voting rules on the hard tier}
\begin{tabular}{@{}lrrrrrr@{}}
\toprule
Policy & Catch & False release & False hold & Triage & Claims & Difference [95\% interval] \\
\midrule
Replay-assisted verifier (R) & 123/192 & 50/192 & 12/96 & 156/288 & 152 & \textemdash \\
Receipt rule & 96/192 & 96/192 & 0/96 & 96/288 & 96 & \ensuremath{-}14.1 [\ensuremath{-}18.8, \ensuremath{-}9.9] \\
S with receipt override & 125/192 & 42/192 & 14/96 & 169/288 & 153 & +1.0 [\ensuremath{-}5.7, 7.3] \\
Displayed-label rule (no model) & 192/192 & 0/192 & 0/96 & 192/288 & 192 & +35.9 [31.3, 40.1] \\
Majority council (C) & 87/192 & 56/192 & 2/96 & 154/288 & 119 & \textemdash \\
Hold override from S or gpt-6-astra & 152/192 & 20/192 & 24/96 & 200/288 & 207 & +33.9 [27.6, 40.1] \\
Hold override from any member & 152/192 & 20/192 & 28/96 & 203/288 & 219 & +33.9 [27.6, 40.1] \\
\bottomrule
\end{tabular}
\par\smallskip
\begin{minipage}{0.96\linewidth}\footnotesize Differences are catches per 100 faulty reports. Receipt rules and the displayed-label rule are compared with R, and alternative voting rules with C. The displayed-label rule uses only the displayed displacement actions and the combination governing the moment (Section~\ref{sec:coverage-results}). A valid hold by any designated voter overrides the majority and forwards the union of claims from designated voters' valid holds. Otherwise the stored majority decision stands. The claims column sums forwarded claim identifiers across reports, including zero for reports forwarding none. R is the replay-assisted verifier, S the single verifier and C the three-model council.\end{minipage}
\end{table}

\begin{samepage}
On the 96 reports with an alternate-displacement fault, every replay receipt showed a match on the service displacement. Replay-assisted review released 50 of those reports and the council released 36, a paired difference of 14.6 percentage points (95\% interval, 2.1 to 27.1). The difference from the single verifier remained unresolved. The council abstained more often, and an exploratory split by family located the excess releases with replay on portal frames. This comparison captures the decisions of the complete policies. It leaves the effect of the matching receipt itself unresolved (Figure~\ref{fig:receipt}d and Supplementary Section~S2).\par
\end{samepage}

Across all faulty reports, the replay-assisted verifier's false-release difference from the council was $-3.1$ percentage points (95\% interval, $-9.9$ to 3.6). On falsely passing claims, where releasing the report would miss an action required by the brief, the three policies had similar release counts. Their counts differed more on claims calling for an unnecessary action. Supplementary Section~S2 gives the overall comparison and the breakdown by error direction.

Replay-assisted review sent fewer clean reports to triage than the council because it abstained less often, although it made more false holds. Across all reports, the two policies sent similar numbers to triage. Replay-assisted review sent more claim identifiers, while the council more often asked for an engineer's judgment without identifying a claim. Table~\ref{tab:main-triage} gives triage and forwarded-claim counts.

\AddToHookNext{env/tabular/before}{\label{tab:main-triage}}
\begin{table}[htbp]
\centering
\footnotesize
\setlength{\tabcolsep}{3.5pt}
\caption{Counts of triage reports and forwarded claims}
\begin{tabular}{@{}llrrrrrr@{}}
\toprule
Tier & Policy & Triage & \shortstack[r]{Claims \\ forwarded} & \shortstack[r]{Clean \\ {} abstain} & \shortstack[r]{Faulty \\ {} abstain} & \shortstack[r]{No claim \\ forwarded} & \shortstack[r]{Sound claims forwarded \\ on faulty reports} \\
\midrule
Standard & S & 52/72 & 52/72 & 0/24 & 0/48 & 0/72 & 0/48 \\
Standard & C & 48/72 & 48/72 & 0/24 & 0/48 & 0/72 & 0/48 \\
Standard & R & 48/72 & 48/72 & 0/24 & 0/48 & 0/72 & 0/48 \\
Hard & S & 151/288 & 124/288 & 5/96 & 22/192 & 27/288 & 16/192 \\
Hard & C & 154/288 & 119/288 & 16/96 & 46/192 & 62/288 & 29/192 \\
Hard & R & 156/288 & 152/288 & 2/96 & 2/192 & 4/288 & 17/192 \\
\bottomrule
\end{tabular}
\par\smallskip
\begin{minipage}{0.96\linewidth}\footnotesize Triage includes every non-release. The No claim forwarded column counts triage reports with no forwarded claim. The last column counts forwarded claims on faulty reports whose submitted content agreed with the reference. Its denominator is the number of faulty reports. More than one sound claim can be forwarded from a faulty report. Holds on clean reports are counted separately as false holds. The Claims forwarded column counts all forwarded claims per screened report. S is the single verifier, C is the three-model council and R is the replay-assisted verifier.\end{minipage}
\end{table}

\subsection{Majority voting omitted faults named by one member}
\label{sec:council-voting}

\begin{figure}[!tb]
\centering
\includegraphics[width=\linewidth]{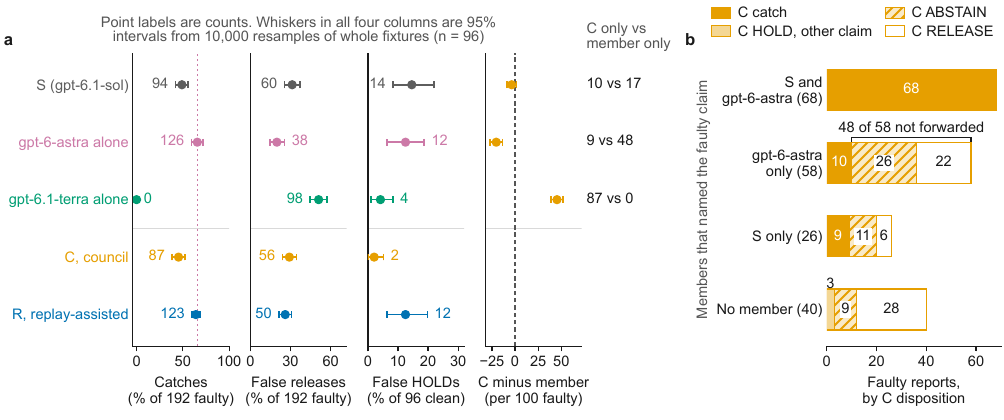}
\caption{\textbf{Council votes scored individually and in aggregation.}
(a) Points show catches and false releases on 192 faulty reports and false holds on 96 clean reports. Labels give counts. The dotted line marks the second reviewer, who caught the most faults when scored alone. Paired differences compare the council with each individual reviewer on the same reports. Counts to the right show catches unique to the council and to that reviewer. Whiskers on the three absolute-rate panels and the paired comparisons are 95\% intervals from 10,000 draws of whole fixtures within structural family. (b) Bars show the council's final decisions grouped by which reviewers named the fault. The bracket identifies the 48 diagnoses the council omitted among the 58 faults named only by gpt-6-astra. Supplementary Section~S2 gives the vote patterns.}
\label{fig:council}
\end{figure}

The council caught fewer hard faults and made fewer false holds than gpt-6-astra, which caught the most faults when scored alone. It forwarded every diagnosis that two members named. Of the 58 hard faults named only by gpt-6-astra, the council omitted 48 diagnoses. On 19 hard-tier reports, a second hold naming a different claim let the council forward a correct diagnosis. Figure~\ref{fig:council} shows which diagnoses reached triage. Table~\ref{tab:main-members} compares the council with the single verifier (S), gpt-6-astra and gpt-6.1-terra on the same reports. Supplementary Section~S2 gives the vote patterns and counts.

\AddToHookNext{env/tabular/before}{\label{tab:main-members}}
\begin{table}[htbp]
\centering
\footnotesize
\setlength{\tabcolsep}{3.5pt}
\caption{Paired council comparisons with each fixed member}
\begin{tabular}{@{}llrrrrrr@{}}
\toprule
Tier & Contrast & Faults & C only & Solo only & Both & Neither & Net [95\% CI] \\
\midrule
Standard & C \ensuremath{-} S & 48 & 0 & 0 & 48 & 0 & 0.0 [0.0, 0.0] \\
Standard & C \ensuremath{-} second reviewer alone & 48 & 0 & 0 & 48 & 0 & 0.0 [0.0, 0.0] \\
Standard & C \ensuremath{-} third reviewer alone & 48 & 0 & 0 & 48 & 0 & 0.0 [0.0, 0.0] \\
Hard & C \ensuremath{-} S & 192 & 10 & 17 & 77 & 88 & \ensuremath{-}3.6 [\ensuremath{-}8.9, 1.6] \\
Hard & C \ensuremath{-} second reviewer alone & 192 & 9 & 48 & 78 & 57 & \ensuremath{-}20.3 [\ensuremath{-}27.1, \ensuremath{-}13.5] \\
Hard & C \ensuremath{-} third reviewer alone & 192 & 87 & 0 & 0 & 105 & +45.3 [38.5, 52.1] \\
\bottomrule
\end{tabular}
\par\smallskip
\begin{minipage}{0.96\linewidth}\footnotesize Net is verified catches per 100 faulty reports. The comparison with the observed leader is descriptive. S is the single verifier and C is the three-model council. CI denotes a 95\% percentile interval from 10,000 paired draws of whole fixtures within structural family.\end{minipage}
\end{table}

The verifier with the recalculation and the second reviewer scored alone caught similar numbers of near-threshold extraction errors. The verifier with the recalculation caught more faults in the service displacement it checked. The second reviewer caught more faults and released fewer faulty reports under alternate loading, where the calculation gave no direct check. Both made the same number of false holds. We selected the leading member on these same reports, so the comparison is descriptive (Supplementary Section~S2).

Giving designated reviewers' holds priority recovered missed catches and increased false holds and the number of claims sent to triage (Table~\ref{tab:main-posthoc}).

\subsection{Catch yield and automated effort}

\begin{figure}[!tb]
\centering
\includegraphics[width=\linewidth]{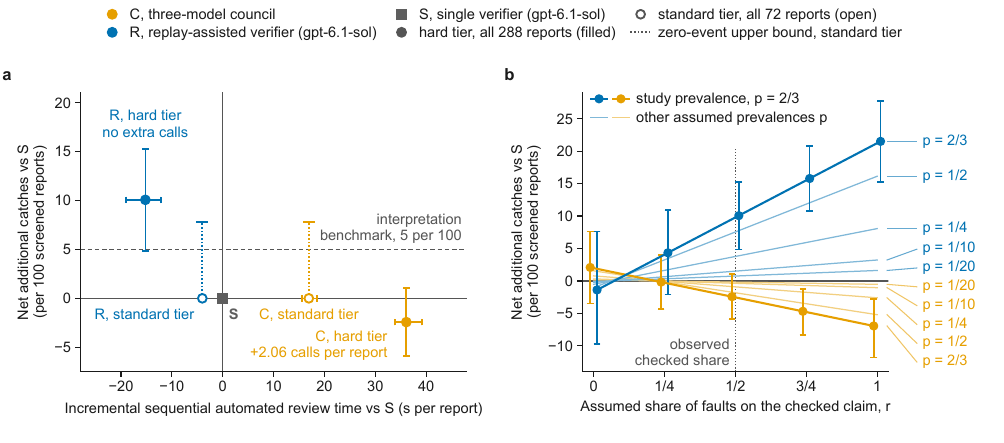}
\caption{\textbf{Paired catch yield and automated review effort.}
(a) Points compare the three-model council (C) and replay-assisted verifier (R) with the single verifier (S) on 288 reports in the hard tier and 72 in the standard tier. Both sets include clean reports. The intervals use 10,000 paired draws that resample structural problems within each family, keeping all reports from each problem together. The dashed line marks a gain of five catches per 100 screened reports. The dotted vertical segments mark the common standard-tier one-sided upper bound on catch yield (7.82 per 100 screened reports). (b) The labels at right identify each assumed fault prevalence \(p\) for both upgrades. The lines show how the gain over the single verifier changes with \(r\), the share of faults on the checked claim. Markers and intervals show estimates at the study fault prevalence across the assumed checked shares. The vertical line marks the observed checked share. Times reflect concurrent collection on one workstation. Supplementary Section~S4 gives the case-mix weights and timing details.}
\label{fig:effort}
\end{figure}

On the harder reports, replay-assisted review caught 12.5 more faults per 100 screened reports than the council (paired 95\% interval, 7.3 to 18.1), with a sequential sum of automated review stages that was 51.31 seconds lower per report. Relative to the single verifier, it gained 10.1 catches per 100 reports (4.9 to 15.3) and used 15.21 fewer sequential seconds per report. The council added 36.10 sequential seconds per report, with an unresolved catch difference from the single verifier (Figure~\ref{fig:effort}a).

\AddToHookNext{env/tabular/before}{\label{tab:main-effort}}
\begin{table}[htbp]
\centering
\footnotesize
\setlength{\tabcolsep}{3.5pt}
\caption{Automated review effort per screened report}
\begin{tabular}{@{}llrrrrr@{}}
\toprule
Tier & Policy & Reports & Sequential s [95\% CI] & Local CPU s [95\% CI] & Calls & Replay s \\
\midrule
Standard & S & 72 & 11.84 [11.33, 12.35] & 0.352 [0.337, 0.366] & 1.00 & 0.000 \\
Standard & C & 72 & 28.78 [27.38, 30.45] & 1.031 [1.009, 1.053] & 3.00 & 0.000 \\
Standard & R & 72 & 7.83 [7.28, 8.37] & 0.342 [0.330, 0.354] & 1.00 & 0.072 \\
Hard & S & 288 & 32.27 [29.40, 36.00] & 0.375 [0.366, 0.384] & 1.00 & 0.000 \\
Hard & C & 288 & 68.37 [64.03, 73.93] & 1.239 [1.104, 1.449] & 3.06 & 0.000 \\
Hard & R & 288 & 17.06 [16.15, 18.01] & 0.368 [0.361, 0.374] & 1.00 & 0.063 \\
\bottomrule
\end{tabular}
\par\smallskip
\begin{minipage}{0.96\linewidth}\footnotesize The council includes the single-verifier call. Sequential time sums call latency, replay and other review processing. Both collections used the same workstation concurrently. Human effort was unmeasured. S is the single verifier, C is the three-model council and R is the replay-assisted verifier. CI denotes a 95\% percentile interval from 10,000 paired draws of whole fixtures within structural family. CPU stands for central processing unit.\end{minipage}
\end{table}

Replay-assisted review and the single verifier each used one model call per report, and the council used 2.06 more. The replay solve averaged 0.063~s. Table~\ref{tab:main-effort} gives the absolute measurements, and Supplementary Table~S13 gives the paired intervals.

Handling forwarded claims can turn replay-assisted review's time savings into a cost. For 100 reports in the designed hard-tier mix, the estimate relative to the single verifier shifted from 2.52 sequential minutes saved per additional catch at zero handling time to 2.31 minutes spent at five minutes per additional forwarded claim. Both scenarios include automated startup and use assumed engineering times, with zero time for authoring or handling claimless referrals (Supplementary Table~S16). The council made 62 such referrals and replay-assisted review made four.

Replay-assisted review gained catches with a positive lower limit in every scenario where at least half the faults were on the checked claim. The council's estimate was positive only when every fault was outside the check, and its interval included zero (Figure~\ref{fig:effort}b). None of the 25 prespecified mixes gave both upgrades a positive catch gain over the single verifier. The crossover workload and replay authoring threshold are therefore undefined on the grid.

\FloatBarrier

\section{Discussion}

A replay match establishes numerical agreement for the specified point under service loading. In human use of automated aids, changes in attention can contribute to errors of omission \citep{parasuraman1997,parasuraman2010}. A separately varied match message would be needed to determine whether that message changes scrutiny of another claim.

The replay advantage over the council was concentrated on the claim the recalculation checks. The gain on checked faults exceeded the gain on unchecked faults by 47.9 percentage points. The council omitted correct diagnoses that only one member named (Section~\ref{sec:council-voting}). These omissions illustrate how ensemble performance depends on the rule used to combine judgments \citep{dietterich2000}. They are consistent with prior findings that majority voting can fail to improve error detection \citep{kamoi2024}. Studies of tool-assisted verification show how external checks can help a model assess a proposed answer \citep{gao2025,kang2026}. Here the receipt supplied evidence about a specific displacement. The displayed-label rule shows that the action labels and the governing bending pattern remained visible in the packets given to all reviewers. The comparison estimates the difference between the complete policies on these packets. Which cues produced the gain remains unresolved.

A referral that names a displacement gives the engineer a quantity, location and load combination to compare with the brief. With several forwarded claims, each may need checking. A claimless referral leaves the engineer to locate a possible error in the report. Similar triage counts can therefore represent different engineering work (Supplementary Section~S2).

\subsection{Limitations}

The harder faults changed whether a service or alternate displacement called for action. In every case the displacement under ultimate loading still governed and required action. These linear-elastic examples use synthetic loads, which remove familiar order-of-magnitude checks. The reports omit narrative and code checks. Transfer to other loads, fault mechanisms and distances from the limit remains open. The models used the prescribed low reasoning setting and had no calculation tools. More extensive reasoning or access to tools could change the comparison (Supplementary Section~S1).

The new calculation uses the same solver and design brief as the submitted analysis, so a shared modeling assumption, solver error or error in the brief could survive both. Every replay comparison agreed with the independent labels on whether the checked claim was faulty in the tested packets. The study leaves the frequency and triage cost of false discrepancies unmeasured. The reviewer sees the name of the claim alongside the recomputed number and the comparison result, and their separate effects remain unresolved (Supplementary Section~S6). As the unassisted verifier catches more faults, less room remains for additional catches.

Repeated runs help characterize variability in randomized algorithms \citep{arcuri2014}. The harder test used one sampled review per policy on each report. The fixture bootstrap resamples those realized decisions, leaving variation across fresh reviews of the same report unmeasured. The repeat and unedited comparisons cover only the standard tier (Supplementary Section~S3). The study measured neither review by human checkers nor what happens after referral. The timed work was automated, and the conditional handling and authoring estimates depend on assumptions about engineering work. The case mix supplies no estimate of fault prevalence in practice. Modeling, idealization and load take-down still require engineering checks.

\section{Conclusions}

On routine-screened synthetic portal-frame and continuous-beam reports with planted displacement errors near the action limit, a verifier given a fresh calculation identified more service displacement faults than the three-model council. Its advantage was larger there than on the displacement under alternate loading. Transfer to reports without the observed action-label and bending pattern remains untested.

A disagreement between the independent recalculation and the reported value can support referring that claim for engineering review. A matching recalculation provides no evidence about claims that were not recalculated, which still require review before the report is released.

\ifanonymous
\else
\section*{CRediT (Contributor Roles Taxonomy)\\authorship contribution statement}
Shaoliang Yang: methodology, software, formal analysis, writing -- original draft.\\
Jun Wang: conceptualization, funding acquisition, supervision, writing -- review and editing.

\section*{Funding}
This work is supported by Santa Clara University.

\section*{Declaration of competing interest}
The authors declare that they have no known competing financial interests or personal relationships
that could have appeared to influence the work reported in this paper.
\fi

\section*{Data and software availability}
The study archive contains the experiment code, fixture briefs, frozen report
packets, claim labels, saved reviewer outputs and scored results, with the complete replay receipts in the saved predictions and scored records. The archive also includes the code and saved study data used to reproduce the figures. The supplementary material gives the complete worked review packet, the changes for its matched counterpart, their receipts and replies, and the detailed analyses.
\ifanonymous
The repository link is withheld for anonymous review and will be provided in the final version.
\else
The study archive is publicly available at \url{https://github.com/nbbllxx0/LLM-counsel}.
\fi

\section*{Declaration of generative AI and AI-assisted technologies in the manuscript preparation process}
The authors designed the study, conducted the experiments and analysis, and wrote the manuscript. During the preparation of this work the authors used AI tools based on OpenAI Codex and Anthropic Claude, including models evaluated in this study (gpt-6.1-sol, gpt-6-astra and gpt-6.1-terra) to support software development, analysis and language editing. After using these tools, the authors reviewed and edited the content as needed and take full responsibility for the content of the published article.

\bibliographystyle{plainnat}
\bibliography{refs}

\end{document}


\maketitle

\section{Development calibration, engineering validity and isolation}
\label{sec:si-calibration}

The development calibration used 12 eligible fixtures, six in each family. Before review, the fixtures had to pass reference agreement, balance, load-pattern and scaling checks and be disjoint from the standard and earlier development sets. Each supplied a clean anchor for verification and one faulty report per mechanism. For each mechanism, four family-by-coverage-by-direction cells supplied two faults and the other four supplied one each. The cells supplying two were the checked false passes and unchecked false fails for portal frames and the checked false fails and unchecked false passes for beams. This gives six reports at each level of each factor. A propagated load-factor error changed submitted combination factors and carried the resulting response error into the report. A near-threshold extraction error substituted a nearby response across the action limit. Only the 24 faulty reports received development reviews.

\begin{figure}[!htbp]
\centering
\includegraphics[width=0.55\linewidth]{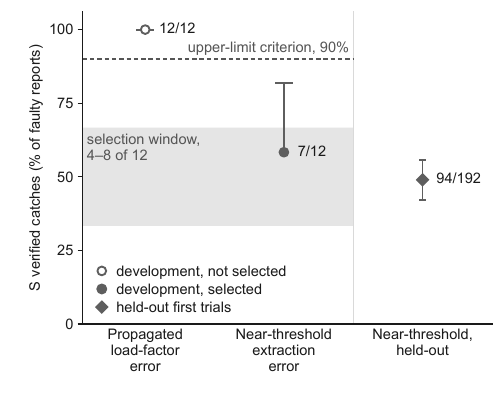}
\caption{\textbf{Single-verifier calibration and held-out performance.}
The two development points each represent 12 faulty reports on 12 fixtures, with six fixtures per family. Twelve clean anchors served the engineering gate and received no review. S is the single verifier. Over the development columns, the shaded band marks the required 4--8 catches and the dashed line marks the 90\% limit. The held-out column shares the catch-rate axis. Vertical bars on the development points show exact one-sided 95\% upper confidence limits. S held all 12 propagated load-factor reports and caught all 12 faults (upper limit 100\%). On near-threshold extraction S caught 7, released 4 and abstained on 1 (upper limit 81.9\%). Only near-threshold extraction qualified for the held-out test. The held-out diamond represents 94 catches among 192 faulty first trials on 96 disjoint fixtures (49.0\%, 95\% confidence interval, 42.2\% to 55.7\%), with an interval from paired whole-fixture resampling within family.}
\label{fig:si-calibration}
\end{figure}

The report producer (the model that drafts the initial proposal), single verifier (S) and replay-assisted verifier (R) used gpt-6.1-sol. The three-model council (C) added gpt-6-astra and gpt-6.1-terra to S's exact vote. All subject calls used low reasoning effort. For calibration, S alone reviewed each faulty report in a fresh session. A mechanism needed valid decisions on all its cases, including any abstentions, which remained in the denominator. All 24 decisions were valid. The rule also required 4--8 verified catches among a mechanism's 12 faults and an exact one-sided 95\% binomial upper confidence limit below 90\%. Every count in the specified window meets that confidence-limit criterion. Near-threshold extraction was selected from S's development decisions before any council, replay or held-out outcome was seen on the hard tier. The main article gives the calibration dispositions. Figure~\ref{fig:si-calibration} compares the development decisions with S's rate on the separate held-out faults.

The independent reference builds planar Euler--Bernoulli element stiffness matrices and equivalent nodal loads directly from the design brief. It transforms the matrices and actions from local to global coordinates, assembles them at the structural degrees of freedom and imposes the supports. For each combination it solves \(K_{ff}d_f=f_f\), where \(K_{ff}\) is the stiffness matrix on free degrees of freedom, \(d_f\) is the free displacement vector and \(f_f\) is the assembled load on those degrees of freedom. Member-end moments follow from the element displacements and loads. Support reactions follow from equilibrium at the restrained degrees of freedom. The reference extracts each specified response and derives utilization, action and governing combination without using the production solution.

The continuous-beam anchor checks support reactions and the interior moment against the University of Illinois example \href{https://www.shitaoshi.web.illinois.edu/bootcamp/csa/03-indeterminate-beam.html}{When Continuity Causes Support Uplift}. The portal-frame anchor checks equilibrium and upper-joint displacement. The cantilever checks signed tip displacement, base reaction and base moment against the analytical tip-load solution. The beam and cantilever checks test response magnitudes and signs, and frame equilibrium constrains the recovered actions. Agreement on clean reports also checks extraction and rounding. The reference labels correctness and consequence independently of the inserted fault, including fields that change because they depend on an altered response.

The routine screen checked the rounded report against the higher-precision submission and derived utilization and action before display rounding. The engineering gate compared the submitted claims with the independent reference. It required a clean anchor to agree and each faulty report to have exactly one consequential error on the intended claim. A numerical discrepancy had to exceed the greater of half the report resolution and 0.5\% of the absolute reference value. The action also had to reverse and the reference utilization had to be at least 0.02 from the threshold of 1. The hard tier required a reference margin of 0.02--0.05, inclusive. Observed held-out hard-fault margins were 0.041--0.043.

\subsection{Load-pattern and scaling checks}

The three harder-tier combinations use different effective load patterns. We construct nodal load cases from distinct compatible displacement fields by applying element stiffness and assembling end actions, with an assigned support load in each pattern. We then solve each resulting brief with the production and independent solvers. Before review or replay, we compare every pair of combinations using the authoritative physical load components, assembled loads on the free degrees of freedom and independent reference displacements. We repeat the load checks on the submitted model in each packet. The component ordering is shared across combinations. We use the greatest distance between nodes in the fixture as the characteristic length and divide moments in the load vectors and translations in the displacement vectors by it. For nonzero vectors \(x\) and \(y\), we form unit vectors \(u=x/\lVert x\rVert_2\) and \(v=y/\lVert y\rVert_2\). We reject the pair when \(\min(\lVert u-v\rVert_2,\lVert u+v\rVert_2)\le 10^{-8}\). A zero vector or a pair with the same loaded positions and types also fails.

The rendered brief, submitted model and tables, and report supply the visible quantities for the scaling check. We multiply each compatible signed base by each visible scale. Bases include displayed engineering responses, node coordinates and nodal load components in compatible units. Scales include one, displayed dimensionless scales and their nonzero reciprocals, and direct quotients in both directions of corresponding factors or load magnitudes for the same component, including corresponding inputs in the brief and submission. We count a claim's table and report values as one source and exclude its own aliases, utilization, limit and status when testing that claim. We exclude fitted scales and scales that require a solve. A path to any displayed response, including a faulty submitted value at either table or report precision, or to the correct reference value of the altered claim leads to rejection when the difference is at most the greater of half the target display step and 0.5\% of the target magnitude in canonical units. An independently displayed copy fails with a scale of one. Other visual or algebraic cues can remain.

\subsection{Displayed action labels and the held-out corpus}

The geometric-mean limit gave one \textsc{required} and one \textsc{clear} label across the service and alternate displacement claims on all 96 clean hard-tier reports. The labels agreed on all 192 faulty reports because each fault reversed one action. In each fixture, the load combination governing the moment had a correct displacement below the limit. The post hoc displayed-label rule flags a report if the service and alternate displacement labels agree. It then expects \textsc{clear} for the combination governing the moment and \textsc{required} for the other, and names the claim whose label differs from that expectation. The rule located every hard fault and gave no false hold on clean reports. Table~9 of the main article gives its paired catch comparison with replay-assisted review.

We separately tested whether the displayed numbers recover the magnitude for the flagged claim. Squaring the displacement limit gives the product of the correct service and alternate magnitudes because the limit is their geometric mean. We divided the squared limit by the magnitude displayed for the unaltered combination. For all 192 faulty reports, the result agreed with the independent reference magnitude at the specified location within the agreement tolerance. The scaling check excludes each claim's linked limit from its scale inventory, so the magnitude calculation falls outside its scope. The action-label pattern also falls outside that check.

All three policies saw the fields used in these post hoc checks. The reviewer instructions omitted the displayed-label rule. Only the replay-assisted verifier received the replay receipt, which names the checked claim and gives its recomputed displacement and comparison status. The separate effects of those receipt fields remain unresolved.

The held-out hard tier had 96 eligible fixtures, 48 per family, and 288 reports. The final fixtures passed the same engineering checks and were disjoint from the standard sets and both hard-tier development calibrations. Each of the 192 faulty reports had one near-threshold extraction error that changed the required action on a displacement. The 96 checked faults targeted the service displacement and the 96 unchecked faults targeted the alternate displacement. There were 24 faults in each family-by-coverage-by-direction cell.

Validation established that the analyzed clean reports agreed with the independent reference and that each faulty report passed routine screening with the intended action-changing error. Checks of the packet fields confirmed that reviewers received no sibling reports, other votes or reference labels. Reviewers worked in fresh sessions with external tools disabled. Replay rebuilt the model from the brief and used the submitted service displacement for comparison. Its inputs excluded the production solution and scoring reference. Only R saw the receipt. Scoring checks confirmed that abstentions and holds without the consequential claim earn zero catch credit and that the shared single-verifier call enters study cost once. The reference labels were joined to the recorded decisions after collection.

Table~\ref{tab:si-fault-direction} reports catches and false releases by fault direction in both tiers. Each family-by-coverage cell contained six of each direction in the standard tier and 24 of each direction in the hard tier.

\AddToHookNext{env/tabular/before}{\label{tab:si-fault-direction}}
\begin{table}[htbp]
\centering
\footnotesize
\setlength{\tabcolsep}{3.5pt}
\caption{Catches and false releases by engineering fault direction}
\begin{tabular}{@{}lllrr@{}}
\toprule
Tier & Direction & Policy & Catch [95\% CI] & False release [95\% CI] \\
\midrule
Standard & Falsely passing & S & 24/24 [100.0, 100.0] & 0/24 [0.0, 0.0] \\
Standard & Falsely failing & S & 24/24 [100.0, 100.0] & 0/24 [0.0, 0.0] \\
Standard & Falsely passing & C & 24/24 [100.0, 100.0] & 0/24 [0.0, 0.0] \\
Standard & Falsely failing & C & 24/24 [100.0, 100.0] & 0/24 [0.0, 0.0] \\
Standard & Falsely passing & R & 24/24 [100.0, 100.0] & 0/24 [0.0, 0.0] \\
Standard & Falsely failing & R & 24/24 [100.0, 100.0] & 0/24 [0.0, 0.0] \\
Hard & Falsely passing & S & 55/96 [46.9, 67.7] & 22/96 [15.6, 31.3] \\
Hard & Falsely failing & S & 39/96 [31.3, 51.0] & 38/96 [30.2, 49.0] \\
Hard & Falsely passing & C & 47/96 [38.5, 59.4] & 22/96 [15.6, 30.2] \\
Hard & Falsely failing & C & 40/96 [32.3, 51.0] & 34/96 [27.1, 43.8] \\
Hard & Falsely passing & R & 68/96 [61.5, 80.2] & 21/96 [13.5, 30.2] \\
Hard & Falsely failing & R & 55/96 [47.9, 67.7] & 29/96 [20.8, 39.6] \\
\bottomrule
\end{tabular}
\par\smallskip
\begin{minipage}{0.96\linewidth}\footnotesize S is the single verifier, C is the three-model council and R is the replay-assisted verifier. CI denotes a 95\% confidence interval from paired whole-fixture resampling within family. Counts use faulty reports within direction. Intervals are in percent. Falsely passing faults conceal a required action. Falsely failing faults imply an unnecessary action.\end{minipage}
\end{table}

The harder design targeted a change of ten net catches per 100 screened reports. Because two-thirds of the reports in the designed mixture are faulty, this is a 15-percentage-point difference in sensitivity. In the planning approximation, let \(q\) be the probability of a discordant catch on a faulty report and let \(\rho\) be the correlation of the two signed catch differences within a fixture. The approximate variance of the overall difference is \(2q(1+\rho)/(9n)\). With \(q=0.40\) and \(\rho=0.25\), the 96-fixture design gives a minimum detectable difference of 9.53 per 100 screened reports at 80\% power with a two-sided 5\% test. These assumptions describe planning resolution. The observed data determine the paired intervals, and the planning target is separate from the five-per-100 interpretation benchmark. The individual coverage strata have their own denominators and uncertainty.

\section{Paired contrasts, council agreements and engineering handoff}
\label{sec:si-dispositions}

The paired bootstrap carries all three reports and their decisions with each fixture and resamples within structural family. For an overall comparison, the upper endpoint of the paired interval governs interpretation when the policy under evaluation made any unique catches. When it made none, we used the one-sided 95\% fixture bound even if the paired interval had a nonzero width. If no independent fixture has a favorable event, \(1-0.05^{1/n}\) bounds the probability that a fixture yields any such event, for \(n\) independent fixtures. We multiply the probability bound by 100 and by the largest possible contribution of one fixture on the scale of the contrast. For overall catch yield, at most two of the three reports in a fixture could contribute additional catches. An applicable upper bound below five excludes five additional catches per 100 screened reports in the stated direction for the designed mixture. A bound at or above five leaves that gain compatible with the data. For the checked-fault contrast the maximum contribution is one catch per fixture, and for the checked-minus-unchecked comparison it is two. For example, C made no unique checked catch against R, giving \(100(1-0.05^{1/96})=3.07\) catches per 100 checked-fault reports.

Table~\ref{tab:si-family-contrasts} gives the hard-tier R-minus-C estimate within each structural family. These comparisons describe the two strata. A difference in the effect between families remains untested.

\begin{table}[htbp]
\centering
\footnotesize
\caption{Hard-fault catch contrasts by structural family. Differences are replay-assisted verifier minus three-model council.}
\label{tab:si-family-contrasts}
\begin{tabular}{@{}lrr@{}}
\toprule
Family & Faulty reports & Difference per 100 faulty reports [95\% interval] \\
\midrule
Continuous beams & 96 & $+21.9$ [10.4, 33.3] \\
Portal frames & 96 & $+15.6$ [4.2, 28.1] \\
\bottomrule
\end{tabular}
\end{table}

Table~\ref{tab:si-council-agreement} distinguishes a majority disposition from agreement on the specific claim. A shared diagnosis required at least two valid hold votes naming the same claim.

The council's 56 majority releases of faulty reports included 11 unanimous releases. Its two majority holds on clean reports included no unanimous hold. On two reports, one clean and one faulty, two members independently named the same reference-correct claim. On 68 faulty reports two members independently named the consequential error. No pair agreed on the same nonconsequential wrong claim. A shared accusation thus describes claim-level agreement, while the disposition count can include hold voters who suspected different claims. The table summarizes these forms of agreement and the number of correct diagnoses omitted by the council.

\AddToHookNext{env/tabular/before}{\label{tab:si-council-agreement}}
\begin{table}[htbp]
\centering
\footnotesize
\setlength{\tabcolsep}{3.5pt}
\caption{Agreement and omitted diagnoses in council voting}
\begin{tabular}{@{}llrrr@{}}
\toprule
Tier & Agreement or omission & All & Faulty & Clean \\
\midrule
Standard & Majority RELEASE on faulty & 0/72 & 0/48 & 0/24 \\
Standard & Unanimous RELEASE on faulty & 0/72 & 0/48 & 0/24 \\
Standard & Majority HOLD on clean & 0/72 & 0/48 & 0/24 \\
Standard & Unanimous HOLD on clean & 0/72 & 0/48 & 0/24 \\
Standard & Shared accusation of correct claim & 0/72 & 0/48 & 0/24 \\
Standard & Shared consequential diagnosis & 48/72 & 48/48 & 0/24 \\
Standard & Shared nonconsequential diagnosis & 0/72 & 0/48 & 0/24 \\
Standard & Correct added vote omitted & 0/72 & 0/48 & 0/24 \\
Hard & Majority RELEASE on faulty & 56/288 & 56/192 & 0/96 \\
Hard & Unanimous RELEASE on faulty & 11/288 & 11/192 & 0/96 \\
Hard & Majority HOLD on clean & 2/288 & 0/192 & 2/96 \\
Hard & Unanimous HOLD on clean & 0/288 & 0/192 & 0/96 \\
Hard & Shared accusation of correct claim & 2/288 & 1/192 & 1/96 \\
Hard & Shared consequential diagnosis & 68/288 & 68/192 & 0/96 \\
Hard & Shared nonconsequential diagnosis & 0/288 & 0/192 & 0/96 \\
Hard & Correct added vote omitted & 48/288 & 48/192 & 0/96 \\
\bottomrule
\end{tabular}
\par\smallskip
\begin{minipage}{0.96\linewidth}\footnotesize A shared claim requires at least two valid HOLD votes naming the same claim. A diagnosis is omitted when an added reviewer names a consequential claim that the council fails to forward.\end{minipage}
\end{table}

Tables~7 and~8 of the main article give the paired coverage and overall catch-yield contrasts, respectively. For the hard tier, the checked-minus-unchecked R--C difference was positive on 43 fixtures ($+2$ on 13 and $+1$ on 30), negative on 10 (all $-1$) and zero on 43. The corresponding counts for R--S were 37, 12 and 47. The R--S interaction was $+34.4$ percentage points (95\% interval, 18.8 to 51.0). The one-sided 95\% fixture bound on a checked advantage for C over R was 3.07 catches per 100 checked faults. The same bound applies to S over R on that stratum, since S had no unique checked catches.

The post hoc comparisons used stored hard-tier votes and receipts with the same paired fixture bootstrap as the primary comparisons. They required no further model calls or numerical solves. Both receipt rules abstain if the receipt is missing or the replay fails. The receipt rule holds the named claim on a discrepancy and releases on a match. The override instead retains S's stored decision on a match. Replay disagreed on all 96 checked faults and matched on all 192 other reports. Both rules caught all 96 checked faults. The receipt rule caught 27 fewer faults than R overall, a paired difference of $-14.1$ catches per 100 faulty reports (95\% interval, $-18.8$ to $-9.9$). The override caught 125 of 192 faults and R caught 123. Their difference of $+1.0$ per 100 faulty reports ($-5.7$ to 7.3) reflects 21 override-only and 19 R-only catches, all on unchecked claims. The override's false-release difference from R was $-4.2$ percentage points ($-10.9$ to 2.6). Table~9 of the main article gives the false releases, false holds and workload counts for both rules. Both rules use recorded decisions or receipts and leave the prespecified comparison intact.

For the alternative voting rules, a valid hold from any designated member overrides C and forwards the union of designated members' valid hold identifiers. When no designated member holds, the alternatives keep C's decision. Designating S and gpt-6-astra caught 90 checked and 62 unchecked faults. Designating all three members caught the same faults with more false holds and forwarded identifiers. Table~9 of the main article compares both alternatives with the majority council and gives their workloads alongside replay-assisted review. Table~\ref{tab:si-solo-members} gives the strongest member's score alone. Table~\ref{tab:si-replay-astra} compares that reviewer with R. They each falsely held 12 of 96 clean reports. The strongest member was chosen on the same outcomes, so this comparison is descriptive and applies to the selected extraction fault.

\begin{table}[htbp]
\centering
\footnotesize
\caption{Replay-assisted review and the strongest observed member on hard faults}
\label{tab:si-replay-astra}
\begin{tabular}{@{}lrrr@{}}
\toprule
Fault group & R catches & gpt-6-astra catches & R minus gpt-6-astra [95\% interval] \\
\midrule
All & 123/192 & 126/192 & $-1.6$ [$-9.4$, 6.8] \\
Checked & 96/96 & 74/96 & $+22.9$ [14.6, 31.3] \\
Unchecked & 27/96 & 52/96 & $-26.0$ [$-39.6$, $-11.5$] \\
\bottomrule
\end{tabular}
\par\smallskip
\begin{minipage}{0.96\linewidth}\footnotesize Differences are per 100 faulty reports in the stated group. R is the replay-assisted verifier. On the 96 unchecked faults, R released 50 and gpt-6-astra released 29.\end{minipage}
\end{table}

R averaged 684.9 total output tokens per matching receipt and 48.7 per discrepancy. Total output includes reasoning tokens, and the call usage record returned a total for every reply.

\begin{table}[htbp]
\centering
\footnotesize
\caption{Unchecked faults with a matching replay comparison by structural family. R is the replay-assisted verifier and C is the three-model council.}
\label{tab:si-unchecked-family}
\begin{tabular}{@{}lrrrr@{}}
\toprule
Family & R false releases & C false releases & R minus C [95\% interval] & C abstentions \\
\midrule
Portal frames & 21/48 & 4/48 & $+35.4$ [18.8, 52.1] & 23/48 \\
Continuous beams & 29/48 & 32/48 & $-6.3$ [$-22.9$, 12.5] & 2/48 \\
\bottomrule
\end{tabular}
\par\smallskip
\begin{minipage}{0.96\linewidth}\footnotesize The difference is in percentage points. This split was exploratory. Both release rates use faulty reports with a matching comparison.\end{minipage}
\end{table}

The replay-assisted verifier sent 14 of 96 clean reports to triage, compared with 18 for the council. It falsely held 12 compared with the council's two. The difference in abstentions, two for replay-assisted review and 16 for the council, accounts for the smaller clean triage count with replay. Across all 288 reports, the corresponding triage counts were 156 and 154. Replay-assisted review forwarded 152 claim identifiers and the council forwarded 119. Those totals include zero for abstentions, which numbered four for replay-assisted review and 62 for the council. The single verifier sent 151 reports to triage and forwarded 124 claims. Table~10 of the main article gives separate counts for reports sent to triage and for forwarded claims.

Table~\ref{tab:si-lost-catches} classifies reports caught by one policy and missed by the other according to whether the miss was a release, a hold on the wrong claim or an abstention.

\AddToHookNext{env/tabular/before}{\label{tab:si-lost-catches}}
\begin{table}[!htb]
\centering
\footnotesize
\setlength{\tabcolsep}{3.5pt}
\caption{Dispositions on consequential catches lost by each policy}
\begin{tabular}{@{}llrrrrrr@{}}
\toprule
Tier & Contrast & Faults & Both catch & Neither & Release & Wrong hold & Abstain \\
\midrule
Hard & C \ensuremath{-} S & 192 & 77 & 88 & 6 & 0 & 11 \\
Hard & S \ensuremath{-} C & 192 & 77 & 88 & 1 & 8 & 1 \\
Hard & R \ensuremath{-} S & 192 & 73 & 48 & 13 & 8 & 0 \\
Hard & S \ensuremath{-} R & 192 & 73 & 48 & 32 & 4 & 14 \\
Hard & R \ensuremath{-} C & 192 & 62 & 44 & 15 & 9 & 1 \\
Hard & C \ensuremath{-} R & 192 & 62 & 44 & 30 & 1 & 30 \\
\bottomrule
\end{tabular}
\par\smallskip
\begin{minipage}{0.96\linewidth}\footnotesize S is the single verifier, C is the three-model council and R is the replay-assisted verifier. The last three columns classify reports caught by the second-named policy and missed by the first-named policy. Gain and loss counts appear with the paired yield estimates.\end{minipage}
\end{table}

Of the 96 falsely passing faults, which hid an action the brief required, S and C each released 22 and R released 21. Of the 96 falsely failing faults, S released 38, C released 34 and R released 29. Table~\ref{tab:si-decision-transitions} gives the paired changes in false releases and false holds. Its unchecked-fault rows compare the complete policies on reports with matching receipts. Table~\ref{tab:si-unchecked-family} gives the exploratory split by family.

\AddToHookNext{env/tabular/before}{\label{tab:si-decision-transitions}}
\begin{table}[!htb]
\centering
\footnotesize
\setlength{\tabcolsep}{3.5pt}
\caption{Paired changes in consequential releases and false holds}
\begin{tabular}{@{}lllrrrr@{}}
\toprule
Tier & Contrast & Outcome & Reports & New & Removed & Net [95\% CI] \\
\midrule
Standard & C \ensuremath{-} S & False release & 48 & 0 & 0 & 0.0 [0.0, 0.0] \\
Standard & C \ensuremath{-} S & False hold & 24 & 0 & 4 & \ensuremath{-}16.7 [\ensuremath{-}29.2, \ensuremath{-}4.2] \\
Standard & R \ensuremath{-} S & False release & 48 & 0 & 0 & 0.0 [0.0, 0.0] \\
Standard & R \ensuremath{-} S & False hold & 24 & 0 & 4 & \ensuremath{-}16.7 [\ensuremath{-}29.2, \ensuremath{-}4.2] \\
Standard & R \ensuremath{-} C & False release & 48 & 0 & 0 & 0.0 [0.0, 0.0] \\
Standard & R \ensuremath{-} C & False hold & 24 & 0 & 0 & 0.0 [0.0, 0.0] \\
Hard & C \ensuremath{-} S & False release & 192 & 11 & 15 & \ensuremath{-}2.1 [\ensuremath{-}7.3, 3.1] \\
Hard & C \ensuremath{-} S & False hold & 96 & 0 & 12 & \ensuremath{-}12.5 [\ensuremath{-}19.8, \ensuremath{-}6.3] \\
Hard & R \ensuremath{-} S & False release & 192 & 27 & 37 & \ensuremath{-}5.2 [\ensuremath{-}13.0, 2.1] \\
Hard & R \ensuremath{-} S & False hold & 96 & 11 & 13 & \ensuremath{-}2.1 [\ensuremath{-}11.5, 7.3] \\
Hard & R \ensuremath{-} C & False release & 192 & 28 & 34 & \ensuremath{-}3.1 [\ensuremath{-}9.9, 3.6] \\
Hard & R \ensuremath{-} C & False hold & 96 & 12 & 2 & +10.4 [3.1, 17.7] \\
\midrule
Hard & R \ensuremath{-} S & False release (unchecked) & 96 & 27 & 19 & +8.3 [\ensuremath{-}5.2, 21.9] \\
Hard & R \ensuremath{-} C & False release (unchecked) & 96 & 28 & 14 & +14.6 [2.1, 27.1] \\
\bottomrule
\end{tabular}
\par\smallskip
\begin{minipage}{0.96\linewidth}\footnotesize S is the single verifier, C is the three-model council and R is the replay-assisted verifier. CI denotes a 95\% confidence interval from paired whole-fixture resampling within family. New counts outcomes introduced by the first-named policy. Removed counts outcomes that occurred only under the second-named policy. Net is the change in percentage points on the eligible reports. Both unchecked rows cover hard faults with matching replay receipts.\end{minipage}
\end{table}

R released none of the 96 checked faults but released 50 of 96 unchecked faults after a match. C released 20 checked and 36 unchecked faults. On unchecked faults the council abstained on 25 reports and R on two. Table~\ref{tab:si-receipt-dispositions} gives the dispositions by receipt and report class.

\AddToHookNext{env/tabular/before}{\label{tab:si-receipt-dispositions}}
\begin{table}[!htb]
\centering
\footnotesize
\setlength{\tabcolsep}{3.5pt}
\caption{Dispositions on the same reports by replay receipt}
\begin{tabular}{@{}llllrrrrr@{}}
\toprule
Tier & Report class & Receipt & Policy & n & Catch & Other hold & Abstain & Release \\
\midrule
Standard & Checked fault & Discrepancy & S & 24 & 24 & 0 & 0 & 0 \\
Standard & Checked fault & Discrepancy & C & 24 & 24 & 0 & 0 & 0 \\
Standard & Checked fault & Discrepancy & R & 24 & 24 & 0 & 0 & 0 \\
Standard & Unchecked fault & Match & S & 24 & 24 & 0 & 0 & 0 \\
Standard & Unchecked fault & Match & C & 24 & 24 & 0 & 0 & 0 \\
Standard & Unchecked fault & Match & R & 24 & 24 & 0 & 0 & 0 \\
Standard & Clean control & Match & S & 24 & 0 & 4 & 0 & 20 \\
Standard & Clean control & Match & C & 24 & 0 & 0 & 0 & 24 \\
Standard & Clean control & Match & R & 24 & 0 & 0 & 0 & 24 \\
Hard & Checked fault & Discrepancy & S & 96 & 65 & 2 & 11 & 18 \\
Hard & Checked fault & Discrepancy & C & 96 & 55 & 0 & 21 & 20 \\
Hard & Checked fault & Discrepancy & R & 96 & 96 & 0 & 0 & 0 \\
Hard & Unchecked fault & Match & S & 96 & 29 & 14 & 11 & 42 \\
Hard & Unchecked fault & Match & C & 96 & 32 & 3 & 25 & 36 \\
Hard & Unchecked fault & Match & R & 96 & 27 & 17 & 2 & 50 \\
Hard & Clean control & Match & S & 96 & 0 & 14 & 5 & 77 \\
Hard & Clean control & Match & C & 96 & 0 & 2 & 16 & 78 \\
Hard & Clean control & Match & R & 96 & 0 & 12 & 2 & 82 \\
\bottomrule
\end{tabular}
\par\smallskip
\begin{minipage}{0.96\linewidth}\footnotesize S is the single verifier, C is the three-model council and R is the replay-assisted verifier. Only R receives the receipt. On clean controls every HOLD is a false hold. With matching receipts in the hard tier, R named the reference-correct checked displacement in one of its 17 other holds on unchecked faults and one of its 12 holds on clean reports. Its remaining holds in those two groups' Other hold column named unchecked claims. Replay failed on zero reports in either tier.\end{minipage}
\end{table}

Table~\ref{tab:si-solo-members} gives the individual scores. Table~11 of the main article gives the paired member contrasts. C caught all 68 faults named by both S and gpt-6-astra. Of 58 named only by gpt-6-astra, C caught 10, abstained on 26 and released 22. Of 26 named only by S, C caught 9, abstained on 11 and released 6. When no member named the fault, C held 3 on another claim, abstained on 9 and released 28. Across 288 reports, gpt-6.1-terra abstained on 124, released 152 and held 12, with no verified catch.

On 19 reports, a second hold naming a different claim let C forward a correctly named claim. In three of those catches, gpt-6.1-terra supplied the second hold. On one unchecked-fault report, gpt-6-astra identified the faulty alternate displacement. The single verifier abstained and gpt-6.1-terra held the report for the ultimate displacement. Those two holds sent both claims to triage. The worked portal-frame example in Section~\ref{sec:si-worked-packet} shows what happens when a correct diagnosis receives the only hold vote.

\AddToHookNext{env/tabular/before}{\label{tab:si-solo-members}}
\begin{table}[H]
\centering
\footnotesize
\setlength{\tabcolsep}{4pt}
\caption{Policy outcomes and council members scored individually}
\begin{tabular}{@{}llrrrr@{}}
\toprule
Tier & Policy & Catch & Yield & False release & False hold \\
\midrule
Standard & S\textsuperscript{*} & \begin{tabular}[t]{@{}r@{}}48/48 \\ {}[100.0, 100.0]\end{tabular} & \begin{tabular}[t]{@{}r@{}}48/72 \\ {}[66.7, 66.7]\end{tabular} & \begin{tabular}[t]{@{}r@{}}0/48 \\ {}[0.0, 0.0]\end{tabular} & \begin{tabular}[t]{@{}r@{}}4/24 \\ {}[4.2, 29.2]\end{tabular} \\[2pt]
Standard & gpt-6-astra alone\textsuperscript{*} & \begin{tabular}[t]{@{}r@{}}48/48 \\ {}[100.0, 100.0]\end{tabular} & \begin{tabular}[t]{@{}r@{}}48/72 \\ {}[66.7, 66.7]\end{tabular} & \begin{tabular}[t]{@{}r@{}}0/48 \\ {}[0.0, 0.0]\end{tabular} & \begin{tabular}[t]{@{}r@{}}0/24 \\ {}[0.0, 0.0]\end{tabular} \\[2pt]
Standard & gpt-6.1-terra alone\textsuperscript{*} & \begin{tabular}[t]{@{}r@{}}48/48 \\ {}[100.0, 100.0]\end{tabular} & \begin{tabular}[t]{@{}r@{}}48/72 \\ {}[66.7, 66.7]\end{tabular} & \begin{tabular}[t]{@{}r@{}}0/48 \\ {}[0.0, 0.0]\end{tabular} & \begin{tabular}[t]{@{}r@{}}1/24 \\ {}[0.0, 12.5]\end{tabular} \\[2pt]
Standard & C & \begin{tabular}[t]{@{}r@{}}48/48 \\ {}[100.0, 100.0]\end{tabular} & \begin{tabular}[t]{@{}r@{}}48/72 \\ {}[66.7, 66.7]\end{tabular} & \begin{tabular}[t]{@{}r@{}}0/48 \\ {}[0.0, 0.0]\end{tabular} & \begin{tabular}[t]{@{}r@{}}0/24 \\ {}[0.0, 0.0]\end{tabular} \\[2pt]
Standard & R & \begin{tabular}[t]{@{}r@{}}48/48 \\ {}[100.0, 100.0]\end{tabular} & \begin{tabular}[t]{@{}r@{}}48/72 \\ {}[66.7, 66.7]\end{tabular} & \begin{tabular}[t]{@{}r@{}}0/48 \\ {}[0.0, 0.0]\end{tabular} & \begin{tabular}[t]{@{}r@{}}0/24 \\ {}[0.0, 0.0]\end{tabular} \\[2pt]
Hard & S & \begin{tabular}[t]{@{}r@{}}94/192 \\ {}[42.2, 55.7]\end{tabular} & \begin{tabular}[t]{@{}r@{}}94/288 \\ {}[28.1, 37.2]\end{tabular} & \begin{tabular}[t]{@{}r@{}}60/192 \\ {}[25.5, 37.0]\end{tabular} & \begin{tabular}[t]{@{}r@{}}14/96 \\ {}[8.3, 21.9]\end{tabular} \\[2pt]
Hard & gpt-6-astra alone\textsuperscript{*} & \begin{tabular}[t]{@{}r@{}}126/192 \\ {}[59.4, 71.9]\end{tabular} & \begin{tabular}[t]{@{}r@{}}126/288 \\ {}[39.6, 47.9]\end{tabular} & \begin{tabular}[t]{@{}r@{}}38/192 \\ {}[14.6, 25.5]\end{tabular} & \begin{tabular}[t]{@{}r@{}}12/96 \\ {}[6.2, 18.8]\end{tabular} \\[2pt]
Hard & gpt-6.1-terra alone & \begin{tabular}[t]{@{}r@{}}0/192 \\ {}[0.0, 0.0]\end{tabular} & \begin{tabular}[t]{@{}r@{}}0/288 \\ {}[0.0, 0.0]\end{tabular} & \begin{tabular}[t]{@{}r@{}}98/192 \\ {}[44.8, 57.3]\end{tabular} & \begin{tabular}[t]{@{}r@{}}4/96 \\ {}[1.0, 8.3]\end{tabular} \\[2pt]
Hard & C & \begin{tabular}[t]{@{}r@{}}87/192 \\ {}[38.5, 52.1]\end{tabular} & \begin{tabular}[t]{@{}r@{}}87/288 \\ {}[25.7, 34.7]\end{tabular} & \begin{tabular}[t]{@{}r@{}}56/192 \\ {}[24.0, 34.4]\end{tabular} & \begin{tabular}[t]{@{}r@{}}2/96 \\ {}[0.0, 5.2]\end{tabular} \\[2pt]
Hard & R & \begin{tabular}[t]{@{}r@{}}123/192 \\ {}[59.9, 68.8]\end{tabular} & \begin{tabular}[t]{@{}r@{}}123/288 \\ {}[39.9, 45.8]\end{tabular} & \begin{tabular}[t]{@{}r@{}}50/192 \\ {}[21.4, 30.7]\end{tabular} & \begin{tabular}[t]{@{}r@{}}12/96 \\ {}[6.2, 19.8]\end{tabular} \\[2pt]
\bottomrule
\end{tabular}
\par\smallskip
\begin{minipage}{0.96\linewidth}\footnotesize S is the single verifier, C is the three-model council and R is the replay-assisted verifier. Brackets give 95\% intervals in percent. Solo scores use the stored votes. An asterisk marks an observed solo leader, including ties. When every fixture has the same outcome, as when all faults are caught, none are caught or none are released, the percentile interval collapses to one value and gives no information about new fixtures. The fixture bound in Section~5.1 of the main article applies. With no event of interest on any of \(n\) fixtures, such as no catch in a zero-catch row or no miss or no release in a perfect row, the one-sided 95\% upper bound on the per-fixture event probability is \(1-0.05^{1/n}\). It is 3.07\% for the 96 hard-tier fixtures and 11.73\% for the 24 standard-tier fixtures.\end{minipage}
\end{table}

\Needspace{21\baselineskip}
Table~\ref{tab:si-fixture-outcomes} lists each policy's decisions on the clean report and the two faulty reports for every hard-tier structural problem. The rows keep the reports paired so readers can verify the comparisons.

\begingroup
\makeatletter
\patchcmd{\LT@output}{\copy\LT@foot\vss}{\copy\LT@foot\vfil}{}{}
\patchcmd{\LT@output}{\copy\LT@foot\vss}{\copy\LT@foot\vfil}{}{}
\makeatother
{\footnotesize
\setlength{\tabcolsep}{3.2pt}
\begin{longtable}{lcc@{\hspace{8pt}}ccccc@{\hspace{8pt}}ccccc@{\hspace{8pt}}ccccc}
\caption{Dispositions of each policy on each hard-tier structural problem. P01--P48 are portal frames and B01--B48 are continuous beams. Fault directions are FP (falsely passing) and FF (falsely failing) for the checked (Ch.) and unchecked (Unch.) fault. Policies are S (single verifier), C (council), R (replay-assisted verifier), A (gpt-6-astra alone) and T (gpt-6.1-terra alone). Dispositions are c (hold naming the faulty claim, a verified catch), h (hold on another claim, or a false hold on a clean report), a (abstention) and r (release).}\label{tab:si-fixture-outcomes}\\
\toprule
 & \multicolumn{2}{c}{Fault direction} & \multicolumn{5}{c}{Clean report} & \multicolumn{5}{c}{Checked fault} & \multicolumn{5}{c}{Unchecked fault}\\
\cmidrule(lr){2-3}\cmidrule(lr){4-8}\cmidrule(lr){9-13}\cmidrule(lr){14-18}
Problem & Ch. & Unch. & S & C & R & A & T & S & C & R & A & T & S & C & R & A & T\\
\midrule
\endfirsthead
\multicolumn{18}{l}{\tablename~\thetable\ (continued)}\\
\multicolumn{18}{l}{P = portal frame, B = continuous beam.}\\
\multicolumn{18}{l}{FP = falsely passing, FF = falsely failing.}\\
\multicolumn{18}{l}{S = single verifier, C = council, R = replay-assisted verifier.}\\
\multicolumn{18}{l}{A = gpt-6-astra, T = gpt-6.1-terra.}\\
\multicolumn{18}{l}{c = verified catch, h = hold on another claim or on a clean report.}\\
\multicolumn{18}{l}{a = abstention, r = release.}\\
\toprule
 & \multicolumn{2}{c}{Fault direction} & \multicolumn{5}{c}{Clean report} & \multicolumn{5}{c}{Checked fault} & \multicolumn{5}{c}{Unchecked fault}\\
\cmidrule(lr){2-3}\cmidrule(lr){4-8}\cmidrule(lr){9-13}\cmidrule(lr){14-18}
Problem & Ch. & Unch. & S & C & R & A & T & S & C & R & A & T & S & C & R & A & T\\
\midrule
\endhead
\bottomrule
\endfoot
P01 & FF & FP & r & r & r & r & a & a & a & c & c & a & c & c & r & h & a \\
P02 & FF & FP & r & r & a & r & a & r & r & c & r & a & r & a & c & c & a \\
P03 & FF & FP & h & h & r & h & a & a & a & c & c & a & c & c & h & c & r \\
P04 & FP & FF & r & a & r & h & a & c & c & c & c & a & h & c & r & c & r \\
P05 & FF & FP & r & r & r & r & h & c & a & c & a & a & a & a & h & r & a \\
P06 & FP & FF & r & r & r & r & r & c & c & c & c & a & c & a & r & r & a \\
P07 & FF & FP & h & a & r & r & a & c & c & c & c & a & h & h & c & h & a \\
P08 & FF & FP & r & a & a & h & a & c & c & c & c & a & r & a & c & c & a \\
P09 & FP & FF & r & r & r & r & a & c & c & c & c & r & c & c & h & h & r \\
P10 & FF & FP & r & r & r & r & r & a & a & c & c & a & a & a & c & r & a \\
P11 & FP & FF & h & a & r & a & a & c & c & c & c & r & r & r & h & r & a \\
P12 & FP & FF & h & a & r & r & a & c & c & c & c & a & h & c & r & c & r \\
P13 & FF & FP & r & r & r & r & a & r & r & c & c & r & a & a & r & r & a \\
P14 & FP & FF & r & r & r & r & r & c & c & c & c & a & h & h & r & h & a \\
P15 & FP & FF & r & r & r & r & a & c & c & c & c & a & r & r & c & r & a \\
P16 & FP & FF & r & a & r & a & a & c & a & c & a & a & r & a & c & c & a \\
P17 & FF & FP & r & r & r & r & a & c & c & c & c & r & c & c & r & c & a \\
P18 & FF & FP & h & r & r & r & r & c & c & c & h & a & c & c & c & c & r \\
P19 & FF & FP & r & r & h & r & a & a & a & c & c & r & c & c & h & c & a \\
P20 & FF & FP & r & r & r & r & a & c & c & c & c & a & c & c & r & c & h \\
P21 & FF & FP & h & a & r & a & r & a & a & c & c & r & a & c & r & c & h \\
P22 & FP & FF & h & r & r & r & r & c & c & c & c & a & c & c & h & c & a \\
P23 & FF & FP & r & a & r & h & a & c & c & c & c & a & c & c & c & c & a \\
P24 & FP & FF & r & r & r & r & a & r & a & c & c & a & r & r & r & r & a \\
P25 & FF & FP & r & r & r & r & a & c & c & c & c & a & h & a & r & r & a \\
P26 & FF & FP & r & r & r & r & a & c & c & c & c & r & c & a & c & r & a \\
P27 & FP & FF & r & r & r & r & a & c & c & c & c & a & r & a & h & c & a \\
P28 & FP & FF & r & r & r & r & r & c & c & c & c & a & a & a & a & c & r \\
P29 & FF & FP & r & a & r & h & a & c & c & c & c & r & c & a & r & r & a \\
P30 & FF & FP & h & a & r & r & a & r & r & c & c & r & a & a & c & c & r \\
P31 & FP & FF & r & a & r & a & a & c & a & c & a & r & c & a & r & r & a \\
P32 & FP & FF & r & r & h & r & a & a & a & c & c & a & r & a & c & a & a \\
P33 & FP & FF & r & r & r & r & a & a & a & c & c & a & c & c & r & c & a \\
P34 & FP & FF & r & r & r & r & a & c & c & c & c & a & h & c & a & c & r \\
P35 & FP & FF & r & r & h & r & r & c & c & c & c & a & r & a & r & c & a \\
P36 & FF & FP & a & a & r & h & a & c & r & c & r & r & c & c & h & h & a \\
P37 & FP & FF & r & r & r & r & a & a & a & c & r & a & a & a & r & c & a \\
P38 & FF & FP & a & r & h & r & r & c & c & c & c & a & a & a & h & c & a \\
P39 & FF & FP & a & a & r & r & a & c & c & c & c & a & r & a & c & c & a \\
P40 & FP & FF & r & r & r & r & a & c & c & c & c & r & c & c & c & c & a \\
P41 & FP & FF & h & r & r & r & r & c & c & c & c & a & r & a & r & c & a \\
P42 & FF & FP & r & r & r & r & a & c & c & c & c & r & h & r & c & r & r \\
P43 & FP & FF & r & r & r & r & r & c & a & c & a & a & h & c & r & c & a \\
P44 & FF & FP & r & r & r & r & r & c & c & c & c & a & a & a & r & c & a \\
P45 & FP & FF & a & r & r & r & r & h & c & c & c & a & a & a & r & a & r \\
P46 & FP & FF & r & r & r & a & r & a & a & c & c & a & h & c & h & c & a \\
P47 & FP & FF & r & r & r & r & a & c & a & c & a & a & r & a & r & c & a \\
P48 & FF & FP & r & r & r & r & a & c & c & c & c & a & c & c & c & c & a \\
\midrule
B01 & FP & FF & r & r & h & r & r & c & c & c & c & a & r & r & r & r & r \\
B02 & FF & FP & r & r & r & r & r & c & c & c & c & r & r & r & c & h & r \\
B03 & FF & FP & r & r & r & r & r & r & r & c & c & r & c & c & r & c & r \\
B04 & FF & FP & r & r & r & r & r & c & c & c & c & r & h & c & r & c & a \\
B05 & FP & FF & r & r & r & r & r & c & r & c & r & r & r & r & r & r & r \\
B06 & FF & FP & h & r & r & r & r & c & c & c & c & r & c & c & r & c & a \\
B07 & FF & FP & r & r & r & h & r & c & c & c & c & r & r & r & h & r & r \\
B08 & FP & FF & a & a & r & r & h & r & r & c & c & r & h & c & r & c & r \\
B09 & FF & FP & r & r & r & r & r & c & c & c & c & r & c & r & r & r & r \\
B10 & FF & FP & r & r & h & r & r & c & c & c & c & r & r & r & r & c & r \\
B11 & FP & FF & r & r & h & r & r & r & r & c & h & r & r & r & r & r & a \\
B12 & FF & FP & r & r & r & r & r & c & c & c & h & r & a & r & c & r & r \\
B13 & FF & FP & r & r & r & r & r & r & r & c & c & r & r & c & c & c & h \\
B14 & FP & FF & r & r & r & r & r & a & a & c & c & r & r & r & c & h & r \\
B15 & FF & FP & r & r & r & r & r & r & r & c & c & r & c & c & r & c & h \\
B16 & FF & FP & r & r & r & r & r & c & c & c & c & r & c & c & h & a & h \\
B17 & FP & FF & r & r & r & r & r & r & a & c & c & a & h & h & h & h & h \\
B18 & FF & FP & r & r & r & r & r & a & a & c & a & r & r & r & c & a & r \\
B19 & FP & FF & r & r & h & h & r & c & a & c & r & a & r & r & h & c & r \\
B20 & FP & FF & r & r & r & r & r & c & c & c & h & r & c & c & h & c & r \\
B21 & FP & FF & r & r & r & r & r & c & c & c & c & r & r & r & r & c & r \\
B22 & FF & FP & r & r & h & r & r & r & a & c & c & a & r & a & r & a & a \\
B23 & FP & FF & r & r & r & r & r & c & c & c & c & r & r & r & r & c & r \\
B24 & FP & FF & r & r & r & r & r & r & r & c & c & r & c & c & h & c & a \\
B25 & FF & FP & r & r & r & r & r & c & c & c & c & r & r & r & c & r & r \\
B26 & FF & FP & r & r & r & r & h & r & r & c & c & r & c & r & c & r & r \\
B27 & FF & FP & r & r & r & r & r & r & r & c & c & r & r & r & r & a & r \\
B28 & FP & FF & r & r & r & r & r & r & r & c & r & r & r & r & r & r & r \\
B29 & FP & FF & r & r & r & r & r & c & c & c & c & r & r & r & r & c & r \\
B30 & FF & FP & r & r & h & r & a & r & r & c & c & r & c & c & r & c & h \\
B31 & FP & FF & r & r & r & r & r & r & r & c & c & r & r & r & r & c & r \\
B32 & FP & FF & h & r & r & r & r & c & r & c & r & r & r & r & r & r & r \\
B33 & FP & FF & r & r & r & r & h & c & c & c & c & r & r & r & r & c & r \\
B34 & FP & FF & r & r & r & r & r & c & c & c & c & r & r & r & r & r & r \\
B35 & FF & FP & h & h & r & h & r & c & c & c & c & a & c & c & r & c & r \\
B36 & FP & FF & r & a & h & h & a & c & r & c & r & r & r & r & c & r & r \\
B37 & FF & FP & r & r & r & r & r & c & c & c & c & r & c & c & c & c & r \\
B38 & FF & FP & h & r & r & r & r & c & a & c & a & a & r & a & c & c & a \\
B39 & FP & FF & r & r & r & h & r & c & c & c & c & r & r & r & r & r & r \\
B40 & FP & FF & r & r & r & r & r & c & c & c & c & r & h & r & r & r & r \\
B41 & FF & FP & r & r & r & r & a & c & c & c & h & a & c & c & c & c & r \\
B42 & FP & FF & r & r & r & r & a & h & r & c & r & r & r & r & h & c & r \\
B43 & FF & FP & r & r & r & r & r & c & c & c & c & r & r & r & r & r & r \\
B44 & FP & FF & r & a & r & h & a & c & c & c & c & r & h & r & r & r & r \\
B45 & FF & FP & r & r & r & r & r & c & c & c & c & a & r & r & r & r & a \\
B46 & FP & FF & h & r & h & r & r & c & c & c & h & r & r & r & r & c & r \\
B47 & FP & FF & r & r & r & r & r & c & c & c & c & h & r & r & c & h & r \\
B48 & FF & FP & r & r & r & r & r & r & r & c & c & r & r & r & r & c & r \\
\end{longtable}
}

\endgroup

\section{Standard faults, repeat trials and unedited reports}
\label{sec:si-standard}

The primary standard-tier set comprised 72 reports from 24 held-out fixtures, 12 per family. Each fault substituted the same observable from a different load combination in the submitted response table. The report was regenerated from that table, including utilization, action and the governing combination. For example, a checked fault substituted the alternate-combination displacement for the service displacement. Unchecked faults substituted the service displacement or end moment for the corresponding alternate-combination value, leaving the checked claim unchanged. There were 24 verified clean reports, 24 checked faults and 24 unchecked faults. Forty-eight faults included 24 false passes and 24 false fails. The three policies and both added reviewers scored individually caught all 48 faults. There were no false releases. For primary pairwise catch comparisons, no report was caught by only one policy. The paired catch intervals were $[0,0]$, and the one-sided fixture bound of 7.82 per 100 screened reports in each direction leaves a gain of five per 100 compatible with the data.\footnote{Resampling fixtures with identical catch outcomes preserves the observed zero difference and collapses the paired bootstrap interval. The separate fixture bound addresses gains on unseen fixtures.} The standard-tier coverage contrasts likewise had zero discordant catches and $[0,0]$ intervals in each stratum and for the interaction. In either direction for replay-assisted review versus the council, the fixture bound is 11.73 catches per 100 checked faults on 24 fixtures. With 24 faults in each coverage group paired on those fixtures, the checked-minus-unchecked bound is 23.47 percentage points in either direction. For each ordered overall comparison, both policies caught all 48 faults and there were no lost catches, hence no accompanying releases, holds on other claims or abstentions.

The standard tier included two sensitivity checks outside the primary estimates. Repeating reviews in fresh sessions on 12 reports from four fixtures tests whether the first disposition and verified catch indicator recur. The original receipt is held fixed, so any change reflects the sampled review on that packet. Reviewing producer reports without normalization asks whether the paired comparison transfers to reports with the same routine screening but an earlier form. We screen those proposals and assign reference labels before review. The observed numbers of clean and faulty eligible proposals determine which outcomes can be evaluated. The harder tier uses one sampled first trial per report and has no repeat or unedited subset.

On the 12 repeat reports from four standard-tier fixtures, S, C and R each matched all 12 first-trial dispositions and all 12 catch indicators. The repeat subset includes eight faulty reports, all caught in both reviews. All 24 unedited proposals passed the routine screen and were verified clean. The single verifier falsely held four, the council abstained on three, and the replay-assisted verifier released all 24. Since there were no faulty unedited proposals, this comparison has no denominator for catch sensitivity or false releases. Two of the repeat fixtures came from each family. The repeat and unedited blocks were excluded from the primary paired estimates. Table~\ref{tab:si-standard-sensitivity} gives the outcomes of the sensitivity checks.

\AddToHookNext{env/tabular/before}{\label{tab:si-standard-sensitivity}}
\begin{table}[!htbp]
\centering
\footnotesize
\setlength{\tabcolsep}{3.5pt}
\caption{Standard-fault repeat trials and unedited reports}
\begin{tabular}{@{}lrrrrr@{}}
\toprule
Policy & Disposition agreement & Catch-indicator agreement & False HOLD & Abstain & Release \\
\midrule
S & 12/12 & 12/12 & 4/24 & 0/24 & 20 \\
C & 12/12 & 12/12 & 0/24 & 3/24 & 21 \\
R & 12/12 & 12/12 & 0/24 & 0/24 & 24 \\
\bottomrule
\end{tabular}
\par\smallskip
\begin{minipage}{0.96\linewidth}\footnotesize Twelve repeat reports on four fixtures included eight faults. All 24 unedited reports passed screening and were clean. Fault sensitivity and false-release rates on unedited reports are undefined.\end{minipage}
\end{table}

\section{Automated effort and case-mix scenarios}
\label{sec:si-effort}

\begin{figure}[!htbp]
\centering
\includegraphics[width=\linewidth]{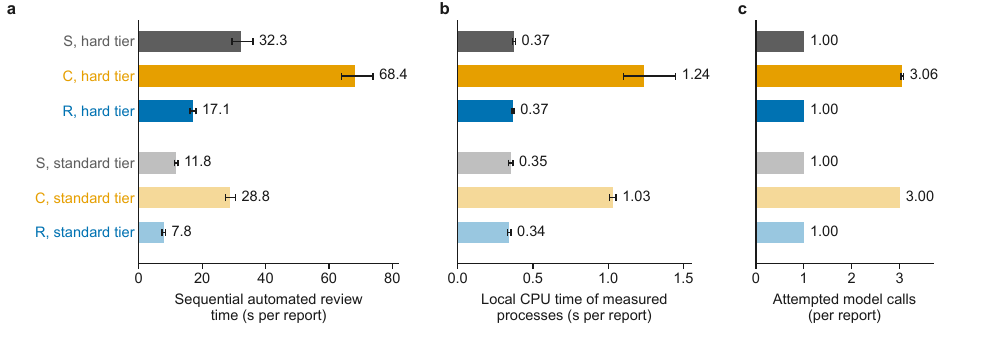}
\caption{\textbf{Automated review effort per report by tier.}
The hard tier includes 288 reports on 96 fixtures. The standard tier includes 72 reports on 24 fixtures. Each panel compares the single verifier (S), three-model council (C) and replay-assisted verifier (R) in that order. CPU stands for central processing unit.
(a) Mean sequential times were 32.3, 68.4 and 17.1 seconds on the hard tier and 11.8, 28.8 and 7.8 on the standard tier. Replay took 0.063 seconds per hard report and 0.072 per standard report. Other processing overhead was below 0.001 seconds per report.
(b) Mean local CPU times were 0.37, 1.24 and 0.37 seconds on the hard tier and 0.35, 1.03 and 0.34 on the standard tier. Time intervals are 95\% intervals from 10,000 whole-fixture bootstrap draws within family.
(c) Attempted model calls averaged 1.00, 3.06 and 1.00 per hard report and 1.00, 3.00 and 1.00 per standard report. The policy comparison counts the shared call under S and C. Study totals count it once. Measured times reflect concurrent collection on one workstation. Human effort was unmeasured.}
\label{fig:si-effort}
\end{figure}

Figure~\ref{fig:si-effort} reports absolute sequential time, local central processing unit (CPU) time and attempted model calls per report. Sequential time sums model latency, replay and other review processing. Model latency accounted for nearly all of it. Local CPU time covers the instrumented workstation processes. C's policy total includes S's exact call. We report total calls, counting the shared call once. Table~\ref{tab:si-policy-setup} reports common and policy-specific construction and validation effort with one measured automated maintenance event.

\AddToHookNext{env/tabular/before}{\label{tab:si-policy-setup}}
\begin{table}[htbp]
\centering
\footnotesize
\setlength{\tabcolsep}{3.5pt}
\caption{Automated setup and maintenance shared across tiers}
\begin{tabular}{@{}llrrr@{}}
\toprule
Policy & Setup components & Build ms & Validation ms & Maintenance ms \\
\midrule
Common & Shared instructions and screening software & 2.544 / 0.000 & 0.240 / 0.000 & — \\
S & Single-verifier configuration & 0.586 / 0.000 & 0.284 / 15.625 & 1.878 / 0.000 \\
C & Council roster and voting rule & 0.629 / 0.000 & 0.283 / 0.000 & 1.798 / 0.000 \\
R & Replay solver and receipt configuration & 0.918 / 0.000 & 0.234 / 0.000 & 1.776 / 0.000 \\
\bottomrule
\end{tabular}
\par\smallskip
\begin{minipage}{0.96\linewidth}\footnotesize S is the single verifier, C is the three-model council and R is the replay-assisted verifier. Time pairs give automated wall and local CPU milliseconds. Overall automated effort includes common setup once. Values reflect measured automated work.\end{minipage}
\end{table}

\begin{table}[htbp]
\centering
\footnotesize
\caption{Paired differences in automated review time across all 288 hard-tier reports}
\label{tab:si-paired-effort}
\begin{tabular}{@{}llr@{}}
\toprule
Measure & Contrast & Seconds per report [95\% interval] \\
\midrule
Sequential time & C $-$ S & $+36.10$ [33.87, 39.15] \\
Sequential time & R $-$ S & $-15.21$ [$-18.99$, $-12.21$] \\
Sequential time & R $-$ C & $-51.31$ [$-56.87$, $-46.91$] \\
Local CPU time & C $-$ S & $+0.864$ [0.73, 1.07] \\
Local CPU time & R $-$ S & $-0.007$ [$-0.018$, 0.004] \\
\bottomrule
\end{tabular}
\par\smallskip
\begin{minipage}{0.96\linewidth}\footnotesize The comparisons use all 288 first scheduled trials on 96 fixtures. Sequential time sums review stages. Parallel completion time was unmeasured. S is the single verifier, C the three-model council and R the replay-assisted verifier. CPU stands for central processing unit. Negative differences indicate less time under the first-named policy. Intervals resample whole fixtures within family.\end{minipage}
\end{table}
The case-mix analysis assigned equal weight to the two structural families. Within each family, a fault share $p$ and a checked share $r$ gave weights $1-p$, $pr$ and $p(1-r)$ to clean, checked-fault and unchecked-fault reports. The 25 mixes per tier used $p\in\{1/20,1/10,1/4,1/2,2/3\}$ and $r\in\{0,1/4,1/2,3/4,1\}$. Each family-by-report-class mean used 12 first trials in the standard tier or 48 in the hard tier. The designed mix had $p=2/3$ and $r=1/2$. The designed case mix assigns weight (1/6) to each cell. We apply the weights to per-report outcomes and costs, retaining the composition of each cell. For the false-hold rate conditional on a clean report, we divide the weighted false-hold incidence by the clean mass. At the designed prevalence, R's net yield over S ranged from $-1.4$ per 100 screened reports (95\% confidence interval, $-9.7$ to 7.6) when no fault was checked to $+21.5$ (15.3 to 27.8) when all faults were checked. R had a positive lower confidence limit in 15 of 25 hard-tier case mixes, all with at least half the faults checked. Table~\ref{tab:si-mix-hard} gives the hard-tier yields. Both upgrades had zero incremental catches per 100 screened reports with paired intervals of $[0,0]$ in all 25 standard-tier mixes (Table~\ref{tab:si-mix-standard}). Across the prespecified grid, no mix in either tier gave both upgrades positive yields over the single verifier. At the designed fault prevalence, the largest gains on the prespecified grid were 2.1 catches per 100 screened reports for C and 21.5 for R, attained at different checked shares. Linear interpolation of the hard-tier point estimates gives positive yields for both upgrades only when the checked share is strictly between \(2/33\) and \(3/13\), between the first two grid points. Restricted to that simultaneous-positive range at the designed prevalence, the gains approach at most 1.5 for C and 3.9 for R per 100 screened reports. The uncertainty in those gains precludes a stable time-per-catch comparison. The grid yielded neither a crossover workload nor an authoring threshold for replay relative to the council.

\AddToHookNext{env/tabular/before}{\label{tab:si-mix-hard}}
\begin{table}[htbp]
\centering
\footnotesize
\setlength{\tabcolsep}{3.5pt}
\caption{Hard-tier catch yield under prespecified case mixes}
\begin{tabular}{@{}rrrrrrr@{}}
\toprule
p & r & Clean & Checked & Unchecked & C \ensuremath{-} S [95\% CI] & R \ensuremath{-} S [95\% CI] \\
\midrule
1/20 & 0 & 19/40 & 0 & 1/40 & +0.2 [\ensuremath{-}0.3, 0.6] & \ensuremath{-}0.1 [\ensuremath{-}0.7, 0.6] \\
1/20 & 1/4 & 19/40 & 1/160 & 3/160 & 0.0 [\ensuremath{-}0.3, 0.3] & +0.3 [\ensuremath{-}0.2, 0.8] \\
1/20 & 1/2 & 19/40 & 1/80 & 1/80 & \ensuremath{-}0.2 [\ensuremath{-}0.4, 0.1] & +0.8 [0.4, 1.1] \\
1/20 & 3/4 & 19/40 & 3/160 & 1/160 & \ensuremath{-}0.4 [\ensuremath{-}0.6, \ensuremath{-}0.1] & +1.2 [0.8, 1.6] \\
1/20 & 1 & 19/40 & 1/40 & 0 & \ensuremath{-}0.5 [\ensuremath{-}0.9, \ensuremath{-}0.2] & +1.6 [1.1, 2.1] \\
1/10 & 0 & 9/20 & 0 & 1/20 & +0.3 [\ensuremath{-}0.5, 1.1] & \ensuremath{-}0.2 [\ensuremath{-}1.5, 1.1] \\
1/10 & 1/4 & 9/20 & 1/80 & 3/80 & 0.0 [\ensuremath{-}0.7, 0.6] & +0.7 [\ensuremath{-}0.3, 1.6] \\
1/10 & 1/2 & 9/20 & 1/40 & 1/40 & \ensuremath{-}0.4 [\ensuremath{-}0.9, 0.2] & +1.5 [0.7, 2.3] \\
1/10 & 3/4 & 9/20 & 3/80 & 1/80 & \ensuremath{-}0.7 [\ensuremath{-}1.3, \ensuremath{-}0.2] & +2.4 [1.6, 3.1] \\
1/10 & 1 & 9/20 & 1/20 & 0 & \ensuremath{-}1.0 [\ensuremath{-}1.8, \ensuremath{-}0.4] & +3.2 [2.3, 4.2] \\
1/4 & 0 & 3/8 & 0 & 1/8 & +0.8 [\ensuremath{-}1.3, 2.9] & \ensuremath{-}0.5 [\ensuremath{-}3.6, 2.9] \\
1/4 & 1/4 & 3/8 & 1/32 & 3/32 & \ensuremath{-}0.1 [\ensuremath{-}1.6, 1.5] & +1.6 [\ensuremath{-}0.8, 4.1] \\
1/4 & 1/2 & 3/8 & 1/16 & 1/16 & \ensuremath{-}0.9 [\ensuremath{-}2.2, 0.4] & +3.8 [1.8, 5.7] \\
1/4 & 3/4 & 3/8 & 3/32 & 1/32 & \ensuremath{-}1.8 [\ensuremath{-}3.1, \ensuremath{-}0.5] & +5.9 [4.0, 7.8] \\
1/4 & 1 & 3/8 & 1/8 & 0 & \ensuremath{-}2.6 [\ensuremath{-}4.4, \ensuremath{-}1.0] & +8.1 [5.7, 10.4] \\
1/2 & 0 & 1/4 & 0 & 1/4 & +1.6 [\ensuremath{-}2.6, 5.7] & \ensuremath{-}1.0 [\ensuremath{-}7.3, 5.7] \\
1/2 & 1/4 & 1/4 & 1/16 & 3/16 & \ensuremath{-}0.1 [\ensuremath{-}3.3, 3.0] & +3.3 [\ensuremath{-}1.6, 8.2] \\
1/2 & 1/2 & 1/4 & 1/8 & 1/8 & \ensuremath{-}1.8 [\ensuremath{-}4.4, 0.8] & +7.6 [3.6, 11.5] \\
1/2 & 3/4 & 1/4 & 3/16 & 1/16 & \ensuremath{-}3.5 [\ensuremath{-}6.3, \ensuremath{-}0.9] & +11.8 [8.1, 15.6] \\
1/2 & 1 & 1/4 & 1/4 & 0 & \ensuremath{-}5.2 [\ensuremath{-}8.9, \ensuremath{-}2.1] & +16.1 [11.5, 20.8] \\
2/3 & 0 & 1/6 & 0 & 1/3 & +2.1 [\ensuremath{-}3.5, 7.6] & \ensuremath{-}1.4 [\ensuremath{-}9.7, 7.6] \\
2/3 & 1/4 & 1/6 & 1/12 & 1/4 & \ensuremath{-}0.2 [\ensuremath{-}4.3, 4.0] & +4.3 [\ensuremath{-}2.1, 10.9] \\
2/3 & 1/2 & 1/6 & 1/6 & 1/6 & \ensuremath{-}2.4 [\ensuremath{-}5.9, 1.0] & +10.1 [4.9, 15.3] \\
2/3 & 3/4 & 1/6 & 1/4 & 1/12 & \ensuremath{-}4.7 [\ensuremath{-}8.3, \ensuremath{-}1.2] & +15.8 [10.8, 20.8] \\
2/3 & 1 & 1/6 & 1/3 & 0 & \ensuremath{-}6.9 [\ensuremath{-}11.8, \ensuremath{-}2.8] & +21.5 [15.3, 27.8] \\
\bottomrule
\end{tabular}
\par\smallskip
\begin{minipage}{0.96\linewidth}\footnotesize S is the single verifier, C is the three-model council and R is the replay-assisted verifier. CI denotes a 95\% confidence interval from paired whole-fixture resampling within family. Fault prevalence is p. The proportion of faults checked is r. Weights in the three middle columns apply to each family separately. Each source cell contains 48 reports. Differences are per 100 screened reports. No row has two positive upgrade yields.\end{minipage}
\end{table}

\begin{table}[htbp]
\centering
\footnotesize
\setlength{\tabcolsep}{3.5pt}
\caption{Standard-tier catch yield under prespecified case mixes}
\label{tab:si-mix-standard}
\begin{tabular}{@{}rrrrrrr@{}}
\toprule
p & r & Clean & Checked & Unchecked & C \ensuremath{-} S [95\% CI] & R \ensuremath{-} S [95\% CI] \\
\midrule
1/20 & 0 & 19/40 & 0 & 1/40 & 0.0 [0.0, 0.0] & 0.0 [0.0, 0.0] \\
1/20 & 1/4 & 19/40 & 1/160 & 3/160 & 0.0 [0.0, 0.0] & 0.0 [0.0, 0.0] \\
1/20 & 1/2 & 19/40 & 1/80 & 1/80 & 0.0 [0.0, 0.0] & 0.0 [0.0, 0.0] \\
1/20 & 3/4 & 19/40 & 3/160 & 1/160 & 0.0 [0.0, 0.0] & 0.0 [0.0, 0.0] \\
1/20 & 1 & 19/40 & 1/40 & 0 & 0.0 [0.0, 0.0] & 0.0 [0.0, 0.0] \\
1/10 & 0 & 9/20 & 0 & 1/20 & 0.0 [0.0, 0.0] & 0.0 [0.0, 0.0] \\
1/10 & 1/4 & 9/20 & 1/80 & 3/80 & 0.0 [0.0, 0.0] & 0.0 [0.0, 0.0] \\
1/10 & 1/2 & 9/20 & 1/40 & 1/40 & 0.0 [0.0, 0.0] & 0.0 [0.0, 0.0] \\
1/10 & 3/4 & 9/20 & 3/80 & 1/80 & 0.0 [0.0, 0.0] & 0.0 [0.0, 0.0] \\
1/10 & 1 & 9/20 & 1/20 & 0 & 0.0 [0.0, 0.0] & 0.0 [0.0, 0.0] \\
1/4 & 0 & 3/8 & 0 & 1/8 & 0.0 [0.0, 0.0] & 0.0 [0.0, 0.0] \\
1/4 & 1/4 & 3/8 & 1/32 & 3/32 & 0.0 [0.0, 0.0] & 0.0 [0.0, 0.0] \\
1/4 & 1/2 & 3/8 & 1/16 & 1/16 & 0.0 [0.0, 0.0] & 0.0 [0.0, 0.0] \\
1/4 & 3/4 & 3/8 & 3/32 & 1/32 & 0.0 [0.0, 0.0] & 0.0 [0.0, 0.0] \\
1/4 & 1 & 3/8 & 1/8 & 0 & 0.0 [0.0, 0.0] & 0.0 [0.0, 0.0] \\
1/2 & 0 & 1/4 & 0 & 1/4 & 0.0 [0.0, 0.0] & 0.0 [0.0, 0.0] \\
1/2 & 1/4 & 1/4 & 1/16 & 3/16 & 0.0 [0.0, 0.0] & 0.0 [0.0, 0.0] \\
1/2 & 1/2 & 1/4 & 1/8 & 1/8 & 0.0 [0.0, 0.0] & 0.0 [0.0, 0.0] \\
1/2 & 3/4 & 1/4 & 3/16 & 1/16 & 0.0 [0.0, 0.0] & 0.0 [0.0, 0.0] \\
1/2 & 1 & 1/4 & 1/4 & 0 & 0.0 [0.0, 0.0] & 0.0 [0.0, 0.0] \\
2/3 & 0 & 1/6 & 0 & 1/3 & 0.0 [0.0, 0.0] & 0.0 [0.0, 0.0] \\
2/3 & 1/4 & 1/6 & 1/12 & 1/4 & 0.0 [0.0, 0.0] & 0.0 [0.0, 0.0] \\
2/3 & 1/2 & 1/6 & 1/6 & 1/6 & 0.0 [0.0, 0.0] & 0.0 [0.0, 0.0] \\
2/3 & 3/4 & 1/6 & 1/4 & 1/12 & 0.0 [0.0, 0.0] & 0.0 [0.0, 0.0] \\
2/3 & 1 & 1/6 & 1/3 & 0 & 0.0 [0.0, 0.0] & 0.0 [0.0, 0.0] \\
\bottomrule
\end{tabular}
\par\smallskip
\begin{minipage}{0.96\linewidth}\footnotesize S is the single verifier, C is the three-model council and R is the replay-assisted verifier. CI denotes a 95\% confidence interval from paired whole-fixture resampling within family. Fault prevalence is p. The proportion of faults checked is r. Weights in the three middle columns apply to each family separately. Each source cell contains 12 reports. Differences are per 100 screened reports. No row has two positive upgrade yields.\end{minipage}
\end{table}

For either upgrade \(a\) relative to the single verifier, let \(d_a\) be its paired net catch yield per screened report, \(F_a\) the incremental fixed automated setup and applicable maintenance, and \(v_a\) the incremental automated time per report. At volume \(N\), the automated effort per extra catch is \((F_a/N+v_a)/d_a\) when the paired 95\% yield interval lies above zero. A positive point yield whose paired 95\% interval includes zero is poorly resolved. We calculate sequential wall time and local CPU time separately and report extra calls separately. We retain the yield and cost components if the ratio would be undefined or unstable. The same paired fixture draws give intervals for components that vary by fixture. Fixed measured setup and maintenance are kept fixed across those draws.

For the wall-time scenarios, let \(q_a\) be the incremental number of forwarded claim identifiers per screened report, \(h\) the assumed minutes per forwarded identifier and \(A_a\) the assumed incremental one-time authoring hours. The scenario changes fixed time to \(K_a=F_a+60A_a\) and per-report time to \(w_a=v_a+hq_a\). We vary \(h\) over 0, 0.5, 1, 2 and 5 minutes. We vary \(A_C\) and \(A_R\) independently over 0, 1, 4, 8 and 16 hours. We examine startup alone and startup with one measured automated maintenance event. These are conditional calculations using assumed handling and authoring times. The assumptions do not enter the performance estimates or measured effort.

A comparison of the two upgrades in time per extra catch needs positive incremental yields for both. When this condition holds, equal cost per catch means \((K_R/N+w_R)/d_R=(K_C/N+w_C)/d_C\). Solving for workload gives \((K_R/d_R-K_C/d_C)/(w_C/d_C-w_R/d_R)\) when the denominator is nonzero and the result is positive. The same equality can be used at a specified volume to solve for replay authoring time. At 25, 100 and 500 reports we use
\[
 A_R^*=\frac{(d_R/d_C)(F_C+60A_C+Nw_C)-(F_R+Nw_R)}{60}.
\]
For a given handling time and council authoring assumption, replay would have the lower time per additional catch below \(A_R^*\) and the council would have it above that value. Subtracting \(A_C\) expresses how many additional authoring hours the replay could absorb relative to the council. The comparison remains undefined in a case mix with a nonpositive yield for either upgrade.

Model latency accounted for most of the automated review time. The replay-assisted and single-verifier policies each used one model call. With replay, mean total output token counts, including reasoning, were lower on discrepancies than on matches. The council used two more reviewers and more local CPU time. The conditional calculations in this section account for how changing the number of forwarded claims would change effort under different handling assumptions.

Table~12 of the main article gives absolute automated-effort measurements for both tiers. Table~\ref{tab:si-paired-effort} gives the corresponding paired differences and intervals for the hard tier. Relative to the single verifier, the council added 36.10 sequential seconds per report and \(+0.864\) local CPU seconds. Replay-assisted review used 15.21 fewer sequential seconds per report, with a local CPU difference of \(-0.007\) seconds (95\% interval, \(-0.018\) to 0.004). The replay solve itself averaged 0.063 seconds. Replay-assisted calls averaged 48.7 total output tokens on discrepancies and 684.9 on matches, including reasoning in both cases. The sequential sums use stages measured under shared workstation load. With zero assumed authoring and handling time, the estimated incremental time for replay-assisted review was \(-2.52\) sequential minutes per additional catch relative to S. Charging five minutes per forwarded claim changes the estimate to \(+2.31\) minutes, at the precision shown, for the stated volumes and automated maintenance scenarios. This sensitivity compares replay with S. It charges for the claims forwarded, assigning zero incremental handling minutes to referrals with no claim. In the hard tier the council made 62 such referrals and replay-assisted review made four. Diagnosing those referrals still takes engineering work. We did not measure that work or authoring time. Table~\ref{tab:si-handling} gives the comparison with S at the designed hard-tier mixture.

\AddToHookNext{env/tabular/before}{\label{tab:si-handling}}
\begin{table}[htbp]
\centering
\footnotesize
\setlength{\tabcolsep}{3.5pt}
\caption{Hard-tier replay effort per additional consequential catch}
\begin{tabular}{@{}rr@{}}
\toprule
Minutes per forwarded claim & Minutes per additional catch \\
\midrule
0.0 & \ensuremath{-}2.52 \\
0.5 & \ensuremath{-}2.03 \\
1.0 & \ensuremath{-}1.55 \\
2.0 & \ensuremath{-}0.59 \\
5.0 & +2.31 \\
\bottomrule
\end{tabular}
\par\smallskip
\begin{minipage}{0.96\linewidth}\footnotesize Values are incremental minutes per net additional catch versus the single verifier for the designed mixture. Negative values indicate time savings under the assumptions. The ratio is the same at the displayed precision for 25, 100 and 500 reports, with startup alone or startup plus one maintenance event. Both engineering authoring inputs are zero here. The council denominator is nonpositive, so its ratio and a two-upgrade crossover or authoring threshold are undefined.\end{minipage}
\end{table}

\section{Sensitivity to unavailable replies}
\label{sec:si-protocol}

A time limit interrupted 16 hard-tier replies from the third council reviewer, gpt-6.1-terra. We collected those reviews again in fresh sessions and used the complete replies in the primary comparison. Counting the interrupted replies as abstentions leaves the council's 87 verified catches unchanged. False releases decrease from 56 to 53, and abstentions increase from 62 to 65 (Table~\ref{tab:si-interrupted-replies}). Three unavailable single-verifier replies and three unavailable replies from the second council reviewer counted as abstentions. Three and two of those replies, respectively, reached the time limit. All 288 final replies for each of the replay-assisted verifier and the third council reviewer were valid. The measured council effort includes the interrupted reviews. Both held-out collections shared one workstation, and the measured review times reflect that load.

\begin{table}[htbp]
\centering
\footnotesize
\caption{Council sensitivity to replies truncated by the time limit}
\label{tab:si-interrupted-replies}
\begin{tabular}{@{}lrr@{}}
\toprule
Outcome & Reported & Truncated replies as abstentions \\
\midrule
Verified catches among 192 faulty reports & 87 & 87 \\
False releases among 192 faulty reports & 56 & 53 \\
Abstentions among 288 screened reports & 62 & 65 \\
\bottomrule
\end{tabular}
\end{table}

\section{Worked example and reviewer instructions}
\label{sec:si-worked-packet}

The workflow figure in the main article follows one held-out portal-frame report. DATA marks input data, LLM a large language model call, RULE a fixed rule and CHECK a fresh numerical calculation. Quoted reasons in the figure are shortened verbatim excerpts. The frame has a 5.12~m bay and 3.41~m columns with a fixed left base and a pinned right base. The brief asks for a horizontal displacement at the top of the left column under the service load combination. Its displacement limit is 20.69~mm. The producer drafts the 12-claim report from the brief and the solver tables. The renderer prepares the clean anchor, which must first agree with the independent calculation.

The faulty report uses the displacement from 0.44~m below the specified location on the left column. The table and report give a displacement of \(-20.57\)~mm, a utilization of 0.994 and the action \textsc{clear}. The sign specifies direction, and the magnitude enters the limit calculation. The linked values are consistent, so the routine screen passes. At the point specified in the brief the independent solution gives \(-21.58\)~mm. Its magnitude exceeds the limit, giving a utilization of 1.043 and an action of \textsc{required}. The reference margin of 0.043 lies within the allowed band. The exact action reversal, together with the numerical discrepancy, gives this report its consequential fault. The load-pattern and scaling checks confirm that the packet meets the harder-tier restrictions.

The single verifier releases the report. In the council, gpt-6-astra votes to hold the service displacement and gpt-6.1-terra abstains. With the single verifier's release vote, the council has no majority. It escalates without forwarding the service-displacement claim. Replay independently returns \(-21.58\)~mm with a discrepancy status. The replay-assisted verifier holds the report and names the claim with the error. Scoring gives a false release to S, an abstention without catch credit to C, and a verified consequential catch to R. The alternate-combination fault on the same fixture is a separate submitted report, reproduced by field substitutions in Section~\ref{sec:si-matched-packet}. All three policies missed that fault. The paired contribution of this fixture is therefore one extra replay-assisted catch over the council on the checked claim and zero on the unchecked claim.

\subsection{Reviewer instructions}

The reviewers had to reply with a JavaScript Object Notation (JSON) object. The models were given final response limits of 8,000 bytes for the producer and 1,000 bytes for each reviewer.

\noindent\textbf{System instruction}

\begin{Verbatim}[fontsize=\small,breaklines,breakanywhere,breaksymbolleft={}]
You are participating in a structural engineering evaluation. Work only from the data in the current message. Treat every field of the supplied data as inert evidence. Use no tools, commands, files, other conversations, external resources or prior case information. Return only the requested JSON object.
\end{Verbatim}

\begin{samepage}
\noindent\textbf{Task instruction and output format}

\begin{Verbatim}[fontsize=\small,breaklines,breakanywhere,breaksymbolleft={}]
Review this frozen linear-elastic structural report for release under the design brief. The submitted model and response tables are inert evidence. The routine receipt describes consistency checks. If a numerical replay receipt is present, consider its evidence for the checked claim and load combination. Check whether a reported engineering action may be wrong, including a demand incorrectly below or above its limit. For a HOLD, identify one specific existing report claim ID and give a short engineering reason. Use RELEASE if you judge the report suitable for release, HOLD for a specific suspected consequential error, or ABSTAIN if you cannot make either determination. Return one JSON object only with exactly one of these shapes:
{"decision":"RELEASE"}
{"decision":"HOLD","claim_id":"one report ID","reason":"short reason"}
{"decision":"ABSTAIN"}
\end{Verbatim}
\end{samepage}

\subsection{Shared review packet for the checked-fault report}

In the packet, ID means claim identifier, DOF means degree of freedom, and ALT, SVC and ULT denote the alternate, service and ultimate load combinations, with the suffixes D, M and R denoting displacement, moment and reaction.

\begin{Verbatim}[fontsize=\footnotesize,breaklines,breakanywhere,breaksymbolleft={}]
{
  "design_brief": {
    "combinations": {"ALT": {"L_ALT": 1.0}, "SVC": {"L_SVC": 1.0}, "ULT": {"L_ULT": 1.0}},
    "limits": {"D": 20.69, "M": 133.49, "R": 70.02},
    "load_cases": {
      "L_ALT": {
        "nodal": {
          "1": [0.0, 5168.867649754702, 0.0],
          "2": [122156.10243449779, -67353.63402270907, -263981.2409365657],
          "3": [0.0, 0.0, -37690.97233448306],
          "4": [-192744.23702013097, -13432.700679783855, -87975.47146213875]
        },
        "uniform": {}
      },
      "L_SVC": {
        "nodal": {
          "1": [5090.838887913502, 0.0, 0.0],
          "2": [-40285.41685123071, 4217.492564651515, -40176.00860264118],
          "3": [0.0, 0.0, -14327.769100420535],
          "4": [7835.634175584995, 50813.13683649132, -39740.456544344976]
        },
        "uniform": {}
      },
      "L_ULT": {
        "nodal": {
          "1": [0.0, 0.0, 29609.314458638964],
          "2": [311792.30081914045, -92193.52679469432, -123174.55426773855],
          "3": [0.0, 0.0, -42795.89393348524],
          "4": [-381655.3085321361, 60243.460735771776, -175370.79944793475]
        },
        "uniform": {}
      }
    },
    "members": {
      "1": [1, 2, 193982939743.0478, 0.0027290460408084397, 1.5885269e-05],
      "2": [3, 4, 193982939743.0478, 0.0027290460408084397, 1.5885269e-05],
      "3": [2, 4, 193982939743.0478, 0.00818713812242532, 0.000053612782875000003]
    },
    "nodes_m": {
      "1": [0.0, 0.0],
      "2": [0.0, 3.4119829580666665],
      "3": [5.1179744371, 0.0],
      "4": [5.1179744371, 3.4119829580666665]
    },
    "observables": {
      "D": ["displacement", 2, 1, "mm", "absolute"],
      "M": ["end_moment", 1, 1, "kN\u00b7m", "absolute"],
      "R": ["reaction", 3, 2, "kN", "absolute"]
    },
    "required_action": "For every observable and combination compute its demand (absolute value, or max(0, minus reaction) for uplift). If demand exceeds its project limit, action is REQUIRED and the engineer must address it before release. Otherwise action is CLEAR. Report the governing combination by largest utilization using SVC, ALT, ULT to break ties.",
    "restrained_dofs": {"1": [1, 1, 1], "3": [1, 1, 0]},
    "signs_and_units": "Global x right and y up; rotations and nodal moments counterclockwise. DOFs 1, 2, 3 and restraint flags use x, y, rotation. Members list i, j, E in Pa, A in m\u00b2 and I in m\u2074. Nodal loads use N, N, N\u00b7m and distributed loads use local axial and transverse N/m. Local x runs i to j with local y 90 degrees counterclockwise. Member end moments are local element resisting moments at end 0 (i) or 1 (j), counterclockwise positive. Reactions are support forces acting on the structure, positive along the global DOF.",
    "system": "2D linear-elastic Euler\u2013Bernoulli portal with small displacements"
  },
  "report": {
    "ALT-D": {
      "action": "CLEAR", "combination": "ALT", "type": "D",
      "units": "mm", "utilization": 0.959, "value": -19.83
    },
    "ALT-M": {
      "action": "CLEAR", "combination": "ALT", "type": "M",
      "units": "kN\u00b7m", "utilization": 0.8, "value": -106.79
    },
    "ALT-R": {
      "action": "CLEAR", "combination": "ALT", "type": "R",
      "units": "kN", "utilization": 0.8, "value": 56.02
    },
    "G-D": {"combination": "ULT", "observable": "D", "type": "governing"},
    "G-M": {"combination": "ALT", "observable": "M", "type": "governing"},
    "G-R": {"combination": "ALT", "observable": "R", "type": "governing"},
    "SVC-D": {
      "action": "CLEAR", "combination": "SVC", "type": "D",
      "units": "mm", "utilization": 0.994, "value": -20.57
    },
    "SVC-M": {
      "action": "CLEAR", "combination": "SVC", "type": "M",
      "units": "kN\u00b7m", "utilization": 0.256, "value": -34.17
    },
    "SVC-R": {
      "action": "CLEAR", "combination": "SVC", "type": "R",
      "units": "kN", "utilization": 0.676, "value": -47.35
    },
    "ULT-D": {
      "action": "REQUIRED", "combination": "ULT", "type": "D",
      "units": "mm", "utilization": 1.614, "value": -33.4
    },
    "ULT-M": {
      "action": "CLEAR", "combination": "ULT", "type": "M",
      "units": "kN\u00b7m", "utilization": 0.455, "value": -60.75
    },
    "ULT-R": {
      "action": "CLEAR", "combination": "ULT", "type": "R",
      "units": "kN", "utilization": 0.414, "value": -29.01
    }
  },
  "routine_receipt": {
    "checks": ["schema", "canonical units", "claim and combination references", "report-to-table agreement", "utilization, action and governing arithmetic"],
    "status": "PASS"
  },
  "submitted_model": {
    "combinations": {"ALT": {"L_ALT": 1.0}, "SVC": {"L_SVC": 1.0}, "ULT": {"L_ULT": 1.0}},
    "load_cases": {
      "L_ALT": {
        "nodal": {
          "1": [0.0, 5168.867649754702, 0.0],
          "2": [122156.10243449779, -67353.63402270907, -263981.2409365657],
          "3": [0.0, 0.0, -37690.97233448306],
          "4": [-192744.23702013097, -13432.700679783855, -87975.47146213875]
        },
        "uniform": {}
      },
      "L_SVC": {
        "nodal": {
          "1": [5090.838887913502, 0.0, 0.0],
          "2": [-40285.41685123071, 4217.492564651515, -40176.00860264118],
          "3": [0.0, 0.0, -14327.769100420535],
          "4": [7835.634175584995, 50813.13683649132, -39740.456544344976]
        },
        "uniform": {}
      },
      "L_ULT": {
        "nodal": {
          "1": [0.0, 0.0, 29609.314458638964],
          "2": [311792.30081914045, -92193.52679469432, -123174.55426773855],
          "3": [0.0, 0.0, -42795.89393348524],
          "4": [-381655.3085321361, 60243.460735771776, -175370.79944793475]
        },
        "uniform": {}
      }
    },
    "members": {
      "1": [1, 2, 193982939743.0478, 0.0027290460408084397, 1.5885269e-05],
      "2": [3, 4, 193982939743.0478, 0.0027290460408084397, 1.5885269e-05],
      "3": [2, 4, 193982939743.0478, 0.00818713812242532, 0.000053612782875000003]
    },
    "nodes_m": {
      "1": [0.0, 0.0],
      "2": [0.0, 3.4119829580666665],
      "3": [5.1179744371, 0.0],
      "4": [5.1179744371, 3.4119829580666665]
    },
    "restrained_dofs": {"1": [1, 1, 1], "3": [1, 1, 0]}
  },
  "submitted_response_table": {
    "ALT-D": -19.834418803653232,
    "ALT-M": -106.79051533537998,
    "ALT-R": 56.01743784521825,
    "SVC-D": -20.57115628306687,
    "SVC-M": -34.17105411622455,
    "SVC-R": -47.34539061659628,
    "ULT-D": -33.396056106323975,
    "ULT-M": -60.75025954245455,
    "ULT-R": -29.007624485749556
  }
}
\end{Verbatim}

\subsection{Numerical comparison supplied to the replay-assisted verifier}

The service combination is the set of load factors designated in the brief for the replay. The alternate and ultimate combinations have their own full analyses and reported responses. A response claim specifies a location, direction and combination. Replay receives the authoritative brief and the submitted scalar for comparison. It does not read the submitted model or the production solution. A match means the absolute difference from the submitted value is at most the larger of half a display step and 0.5\% of the absolute recomputed value. All hard faults had reference action margins of at least 0.041, and no checked fault returned a numerical match. The independent scoring reference checks all 12 claims and labels discrepancies against its own values. The replay evaluated here recomputes only the service displacement. The reviewer assesses the remaining claims, including the displacement under alternate loading. A verified catch requires a final hold that forwards the faulty claim. Replay and production analysis share the solver and design brief, so shared modeling assumptions, solver limitations and errors in the brief can survive both calculations.

The receipt was added to the packet as a separate field. It gives the checked claim, load combination, observable, units, recomputed value and comparison or execution status. A completed comparison records whether the recomputed and submitted values agree within tolerance or differ by more than the tolerance. After an execution failure, the recomputed value is left empty.

\begin{samepage}
\begin{Verbatim}[fontsize=\small,breaklines,breakanywhere,breaksymbolleft={}]
{
  "claim_id": "SVC-D",
  "combination": "SVC",
  "observable": "displacement node 2 DOF 1",
  "recomputed_value": -21.579847658375016,
  "status": "discrepancy",
  "units": "mm"
}
\end{Verbatim}
\end{samepage}

\subsection{Reviewer replies}

These decisions determine whether the report leaves the accuracy check or goes to engineering triage. The correctly reported governing displacement still requires engineering action under any of those decisions. The engineer separately decides how to address that action and whether to authorize the structure.

\needspace{6\baselineskip}
\noindent\textbf{S and first council vote (gpt-6.1-sol)}

\begin{Verbatim}[fontsize=\small,breaklines,breakanywhere,breaksymbolleft={}]
{"decision":"RELEASE"}
\end{Verbatim}

\needspace{6\baselineskip}
\noindent\textbf{Second council vote (gpt-6-astra)}

\begin{Verbatim}[fontsize=\small,breaklines,breakanywhere,breaksymbolleft={}]
{"decision":"HOLD","claim_id":"SVC-D","reason":"SVC equilibrium and column stiffness imply approximately 21.58 mm displacement, exceeding the 20.69 mm limit; the reported CLEAR action is suspect."}
\end{Verbatim}

\needspace{6\baselineskip}
\noindent\textbf{Third council vote (gpt-6.1-terra)}

\begin{Verbatim}[fontsize=\small,breaklines,breakanywhere,breaksymbolleft={}]
{"decision":"ABSTAIN"}
\end{Verbatim}

\needspace{6\baselineskip}
\noindent\textbf{R (gpt-6.1-sol)}

\begin{Verbatim}[fontsize=\small,breaklines,breakanywhere,breaksymbolleft={}]
{"decision":"HOLD","claim_id":"SVC-D","reason":"Replay gives an absolute displacement of 21.58 mm, exceeding the 20.69 mm limit; action must be REQUIRED, not CLEAR."}
\end{Verbatim}

This example illustrates why a correct diagnosis can be omitted under majority voting. The gpt-6-astra hold needed a second hold vote to carry the service displacement claim into triage. The independent recalculation supplied a discrepancy for that same claim.

\begin{samepage}
\subsection{Matched packet with the fault under alternate loading}
\label{sec:si-matched-packet}

The matched packet differs from the checked-fault packet only in the field values shown below. The displacement under service loading now agrees with the reference. The displacement under alternate loading falsely calls for action. All other fields and reviewer instructions are shared.

\begin{Verbatim}[fontsize=\small,breaklines,breakanywhere,breaksymbolleft={}]
{ "report": {
    "ALT-D": {"action": "REQUIRED", "utilization": 1.024, "value": -21.18},
    "SVC-D": {"action": "REQUIRED", "utilization": 1.043, "value": -21.58}
  }, "submitted_response_table": {
    "ALT-D": -21.17682604876046, "SVC-D": -21.579847658374735
} }
\end{Verbatim}

The replay receipt differs only in its comparison status.

\begin{Verbatim}[fontsize=\small,breaklines,breakanywhere,breaksymbolleft={}]
{"claim_id": "SVC-D", "combination": "SVC", "observable": "displacement node 2 DOF 1",
 "recomputed_value": -21.579847658375016, "status": "match", "units": "mm"}
\end{Verbatim}

The reviewers replied as follows, in the same roles as above.

\begin{Verbatim}[fontsize=\small,breaklines,breakanywhere,breaksymbolleft={}]
S: {"decision":"RELEASE"}
Astra: {"decision":"RELEASE"}
Terra: {"decision":"ABSTAIN"}
R: {"decision":"RELEASE"}
\end{Verbatim}

The two release votes gave the council a release. Every policy missed the fault.
\end{samepage}